\documentclass[11pt,a4paper]{article}
\usepackage{authblk}
\usepackage[margin=2.6cm]{geometry}
\usepackage[T1]{fontenc}
\usepackage{lmodern}
\usepackage{amsmath,amssymb,amsthm,mathtools,bm}
\usepackage{enumitem}
\usepackage{microtype}
\usepackage{xcolor}
\usepackage{graphicx}
\usepackage[colorlinks=true,linkcolor=blue,citecolor=blue,urlcolor=blue]{hyperref}
\usepackage[nameinlink,noabbrev]{cleveref}
\numberwithin{equation}{section}
\newtheorem{theorem}{Theorem}[section]
\newtheorem{lemma}[theorem]{Lemma}
\newtheorem{proposition}[theorem]{Proposition}
\newtheorem{corollary}[theorem]{Corollary}
\theoremstyle{definition}

\newtheorem{assumption}[theorem]{Assumption}
\definecolor{StageRed}{RGB}{176,45,45}
\definecolor{StageOrange}{RGB}{205,112,25}
\definecolor{StageBlue}{RGB}{45,105,170}
\definecolor{StagePurple}{RGB}{115,75,155}

\theoremstyle{remark}
\newtheorem{remark}[theorem]{Remark}
\newcommand{\cH}{\mathcal H}

\newcommand{\cS}{\mathcal S}
\newcommand{\cN}{\mathcal N}
\newcommand{\cM}{\mathcal M}
\newcommand{\cX}{\mathcal X}

\newcommand{\cC}{\mathcal C}
\newcommand{\cR}{\mathcal R}
\newcommand{\Tr}{\operatorname{Tr}}
\newcommand{\id}{\operatorname{id}}
\newcommand{\supp}{\operatorname{supp}}

\newcommand{\one}{\mathbb I}
\newcommand{\eps}{\varepsilon}

\newcommand{\fS}{\mathfrak S}  

\title{Joint Classical Communication and Quantum Channel Sensing}
\author{Samad Khabbazi Oskouei$^{1}$, and Stefano Mancini$^{2,3}$}
\affil{\small $^1$Department of Mathematics,  VaP.C., Islamic Azad University, Varamin, Iran.}
\affil{\small $^2$School of Science and Technology, Università di Camerino, Via Madonna delle Carceri 9, I-62032 Camerino, Italy}
\affil{\small $^3$Istituto Nazionale di Fisica Nucleare, Sezione di Perugia, via A. Pascoli, I-06123 Perugia, Italy}
\date{\today}
\begin{document}
\maketitle
\begin{abstract}
We study joint classical communication and quantum channel discrimination in a model where a receiver and a sensor obtain correlated outputs of a single physical interaction. The hypothesis acts on the sensor output through an arbitrary local completely positive trace-preserving (CPTP) map, leaving the receiver marginal channel unchanged. For product-state encoding, we characterize the rate--sensing-exponent region under average decoding error and maximal (worst-message) sensing errors, including the Neyman--Pearson (Stein) regime, for which we prove a strong converse on fixed-composition products. We also establish a composition-constrained communication reliability converse and a simultaneous reliability--sensing achievability result for arbitrary, possibly noncommuting, receiver output states, with a sharper exponent when they commute. We provide both commuting and genuinely noncommuting examples at the qubit level, make the classical reduction explicit, and formulate the communication-capacity optimization under a prescribed sensing constraint. Finally, we treat a sensor that does not know the transmitted message: the sensing problem then concerns the message-averaged output states, we prove that the resulting region is contained in the one with message knowledge, give two achievability bounds (one fully quantum, one for commuting sensor outputs), and show by an exactly solvable example that the containment is strict and that the rate enters the sensing exponent. In an appendix we treat a second sensing task, the estimation of a continuous parameter. 
\end{abstract}


\section{Introduction}

Communication and sensing often have to share the same transmitted signal. A basic information-theoretic abstraction of this situation is the joint communication and channel discrimination problem: a transmitter sends a codeword through a discrete memoryless channel to a receiver, while a sensor, which knows the transmitted codeword, observes the same codeword through one of two possible channels and has to decide which one is active. The goal is to characterize the trade-off between the rate of reliable communication and the two error exponents of the sensor's binary hypothesis test. Ref.~\cite{WuJoudeh} solves this problem for finite-alphabet classical channels. The purpose of this paper is to develop a physically consistent finite-dimensional quantum counterpart.

A quantum counterpart requires some care. In the classical model one input symbol can be copied and supplied to two channels without being changed. An unknown quantum state cannot in general be copied. Hence it is not legitimate to postulate two arbitrary channels acting on the same quantum input and to regard both outputs as simultaneously available. We instead use a \emph{single} joint channel with two output systems, one held by the receiver and one by the sensor. The unknown hypothesis acts on the sensor's system only, through an arbitrary local completely positive trace-preserving (CPTP) map, so the receiver marginal is the same under both hypotheses. The two tasks then share one physical interaction, and what one party gains is in general paid for by the other.

As in the classical problem, the sensor knows the transmitted codeword (equivalently, the message index) when it performs the binary test. We restrict the encoder to a fixed finite alphabet of signal states and to product encodings. This turns the communication part into a classical--quantum (cq) channel coding problem, for which constant-composition codes are available \cite{CsiszarKorner,DalaiWinter}, and it ties the sensing performance of a codeword to its composition. Communication is required to succeed in average error, while the two sensing errors are required to decay in the worst case over messages.

On the technical side, the communication part is controlled by the Holevo information $\chi(P)$ of the induced cq channel, through the HSW coding theorem \cite{Holevo,Schumacher,Winter}. For a constant-composition codeword with composition $P$, the sensor faces a binary test between two product states, and the optimal trade-off between its two error exponents is given by the quantum Hoeffding bound \cite{HayashiPRA,Nagaoka}. In our setting it is expressed through the Petz overlap function \cite{Petz}
$\mu_P(s)$ of the two sensor states, with the exponent $s$ on the state of the null hypothesis (Section \ref{sec:hoeffding}).
A structural feature of the result is that, for a fixed composition, communication and sensing decouple: the rate depends on $P$ only through $\chi(P)$, and the sensing exponents only through $H_P$. The two tasks interact through the choice of the composition $P$ and of the signal ensemble, and through the fact that the receiver and sensor channels are marginals of one interaction.

Our main results are:
\begin{itemize}
\item an achievable rate--exponent region for every composition $P$, with rates $R<\chi(P)$, type-I exponents $E_0\leq r$ and type-II exponents $E_1\leq H_P(r)$ (Section \ref{sec:achievability});
\item a matching converse, based on a type-subcode reduction, the Holevo bound with Fano's inequality, and the quantum Hoeffding converse, so that the region is the closure of a union over compositions $P$ (Section \ref{sec:converse});
\item a composition-constrained converse for the receiver's error exponent, obtained from the Dalai--Winter sphere-packing bound \cite{DalaiWinter}, which involves the same composition $P$ as the sensing exponents (Section \ref{sec:dalai-winter}), and a simultaneous reliability--sensing achievability result for arbitrary, possibly noncommuting, receiver output states, with a sharper exponent when they commute (Section \ref{sec:simultaneous-achievability});
\item the explicit reduction to the classical constant-composition formula, commuting and noncommuting qubit examples, and a variational formulation of the communication capacity under a sensing constraint (Sections \ref{sec:special}, \ref{sec:examples}, \ref{sec:conclusion});
\item the Neyman--Pearson (Stein) regime as the limit $r\downarrow0$ of the Hoeffding region, with a matching strong converse for the sensor on fixed-composition products under a global support condition (Subsection \ref{subsec:fixed-composition-stein});

\item the case of a sensor \emph{without} message knowledge: an outer bound given by the region with message knowledge, an achievable region in terms of the Petz overlap of the average sensor states, a sharper achievable region for commuting sensor outputs in which the rate enters the type-II exponent, and an exactly solved example in which the outer bound is strictly loose (Section \ref{sec:noknowledge}).
\end{itemize}

All the results above concern binary discrimination. To show that the same model accommodates other sensing tasks, Appendix \ref{app:estimation} treats the estimation of a continuous parameter $\theta\in[0,1]$ by the sensor. With message knowledge the rate--precision region is again a union over compositions $P$, with the quantum Fisher information of the composition in place of the Petz overlap, and the mean squared error in place of the two error exponents.

The paper is organized as follows. Section \ref{sec:model} fixes the joint channel model, the codes and the error criteria. Section \ref{sec:hoeffding} introduces the Holevo information, the Petz overlap and the Hoeffding function. Sections \ref{sec:achievability} and \ref{sec:converse} contain the achievability result and the converse. Sections \ref{sec:dalai-winter} and \ref{sec:simultaneous-achievability} treat the receiver's reliability, Section \ref{sec:special} collects special cases and the Neyman--Pearson (Stein) regime, with its strong converse for fixed-composition products, and Section \ref{sec:examples} presents the examples and their numerical evaluation. Section \ref{sec:noknowledge} treats the sensor without message knowledge. Section \ref{sec:conclusion} concludes with a sensing-constrained capacity formulation and open problems. Appendix \ref{app:estimation} contains the estimation task.

\subsection{Comparison with literature}
Regarding related work, the classical problem was introduced for a binary state by Joudeh and Willems \cite{JoudehWillems} and extended to discrete memoryless channels in \cite{WuJoudeh}. There the sensor knows the message, the sensing channel depends on the unknown parameter, and the false-alarm and missed-detection exponents are treated separately. Seo and Lim \cite{SeoLim} obtain a closed-form three-way region between the rate and the two exponents when the communication channel also depends on the state. Their expression uses the tilted distribution, which is the classical dual form of our Hoeffding function. Strong converses for two exponents are given in \cite{AhmadipourWiggerShamai}. With a worst-case (equal-exponent) criterion, Chang et al.\ \cite{ChangEtAl} characterize the region in which the rate is bounded by the worst-case mutual information of the communication channel over the unknown state, and the detection exponent by a $P$-weighted Chernoff information $\phi(P)$ of the sensing outputs. For quantum systems, Wang et al.\ \cite{WangEtAl} treat a cq channel with an unknown parameter that is estimated at the transmitter; their exponent $\phi(P)$ equals $\max_{s}[-\mu_P(s)]$ in our notation, up to the minimization over the parameter pair. Our message-aware region is the asymmetric (Hoeffding) counterpart of these results, with a separate quantum sensor system, and it contains the equal-exponent case at $E_0=E_1$. 
Compared with Ref.~\cite{WangEtAl}, the novelties of the present work are the following. First, the sensor is a separate quantum output system of the same physical interaction that feeds the receiver, so that the communication and sensing channels are two marginals of one joint channel, rather than a parameter that is estimated at the transmitter. Second, the two sensing errors are treated separately through the Hoeffding trade-off $(E_0,E_1)$. This gives the full asymmetric rate--exponent region, which contains the equal-exponent result at $E_0=E_1$ and the Stein regime as the limit $E_0\to0$. Third, besides the rate we address the reliability exponent of the receiver: we prove a converse through the Dalai--Winter sphere-packing bound and an achievability result in which a positive receiver exponent comes with the same sensing region (Section~\ref{sec:simultaneous-achievability}). Fourth, we treat a sensor that does not know the message (Section~\ref{sec:noknowledge}), and, fifth, a different sensing task, the estimation of a continuous parameter (Appendix~\ref{app:estimation}). As far as we could find, these points are not covered by Ref.~\cite{WangEtAl}.
For a sensor that does not know the message (Section \ref{sec:noknowledge}), the closest classical analogue is the bi-static setting of \cite{ChangEtAl}, in which the detector is the receiver itself. There the rate enters the detection exponent and joint decoding and detection outperforms decoding first, as in our results, and only inner bounds are obtained. In contrast, our sensor is a separate quantum system, and we also give an outer bound, a fully quantum achievability bound, and an exactly solved example. 


\section{A common joint channel model}\label{sec:model}

This section fixes the physical model, the codes and the error criteria used in the rest of the paper. The guiding principle is the one stated in the Introduction: the receiver and the sensor are not given two independent copies of the input, but two output systems of a single physical interaction.

\subsection{The joint channel and the two hypotheses}\label{subsec:joint-channel}

Let $A$, $B$, $C$ be finite-dimensional quantum systems: $A$ is the input system prepared by the transmitter, $B$ is the receiver's output system, and $C$ is the sensor's system before the hypothesis acts. Write $\fS(\cH)$ for the set of density operators on $\cH$ (all Hilbert spaces are finite-dimensional throughout). A fixed physical interaction is a CPTP map
\begin{equation}
 \Omega_{A\to BC}:\ \fS(\cH_A)\longrightarrow\fS(\cH_B\otimes\cH_C).
\end{equation}
The simplest case is a coherent interaction, $\Omega(\rho_A)=W\rho_AW^*$ for an isometry $W:\cH_A\to\cH_B\otimes\cH_C$. A general $\Omega$ has a Stinespring dilation with an additional environment that neither party can access; everything below holds for an arbitrary CPTP map $\Omega$.

The unknown hypothesis $\theta\in\{0,1\}$ acts only on the sensor's system, through a CPTP map $\Phi^\theta_{C\to C'}$; hypothesis $0$ is the null hypothesis. The maps $\Phi^0,\Phi^1$ are arbitrary. They include unitaries, $\Phi^\theta(X)=V^\theta X(V^\theta)^*$, but also irreversible noise, loss, and measurement-and-preparation operations. The two joint channels are
\begin{equation}\label{eq:joint-channel}
 \cM^\theta_{A\to BC'}
 = (\id_B\otimes\Phi^\theta_{C\to C'})\circ\Omega_{A\to BC},\qquad\theta\in\{0,1\}.
\end{equation}
Their receiver and sensor marginals are
\begin{align}
 \cN_{A\to B}(\rho_A)&=\Tr_{C'}\cM^\theta(\rho_A)=\Tr_C\,\Omega(\rho_A),\label{eq:N-marginal}\\
 \cS^\theta_{A\to C'}(\rho_A)&=\Tr_B\cM^\theta(\rho_A)=\Phi^\theta\bigl(\Tr_B\,\Omega(\rho_A)\bigr).
 \label{eq:S-marginal}
\end{align}
The receiver marginal does not depend on $\theta$: a trace-preserving operation acting on a subsystem that is traced out cannot change the remaining marginal. More explicitly, $\Tr_{C'}[(\id_B\otimes\Phi^\theta)(X_{BC})]=\Tr_C X_{BC}$ for every operator $X_{BC}$. Thus the receiver observes the same channel $\cN$ under both hypotheses, whereas the sensor observes one of the two channels $\cS^0$ and $\cS^1$.

The two tasks share one interaction, so the channels $\cN$ and $\cS^\theta$ cannot be chosen independently of each other: both are marginals of $\Omega$, and information that one party gains is in general disturbance for the other (see the cloner in Section \ref{sec:commqubit}). The joint output on $BC'$ is in general correlated. However, the receiver measures $B^n$ and the sensor measures $C'^n$ separately, and all error criteria below depend only on the marginals $\cN$ and $\cS^\theta$. The correlations therefore matter only through the constraint that $\cN$ and $\cS^0,\cS^1$ come from a single interaction. Giving the two parties independent copies of the input would describe a different model, which is not available for unknown quantum states by the no-cloning theorem.

The classical model is a special case. Let the input be classical, i.e.\ diagonal in a basis $\{|x\rangle\}$, and let $W(y|x)$ be a discrete memoryless channel to the receiver. The interaction
\begin{equation}
 \Omega(\rho)=\sum_x\langle x|\rho|x\rangle\sum_yW(y|x)\,|y\rangle\langle y|_B\otimes|x\rangle\langle x|_C
\end{equation}
sends the symbol through $W$ to the receiver and copies it to the sensor. Copying is possible because the input is classical. With classical maps $\Phi^\theta$ this is the setting of \cite{WuJoudeh}, in which the sensor observes the same codeword through one of two channels.


\subsection{Signal alphabet, codes, and errors}\label{subsec:codes}

Fix a finite alphabet $\cX$ and a signal-state map
\begin{equation}
 x\longmapsto \rho_x\in\fS(\cH_A),\qquad x\in\cX.
\end{equation}
The induced classical--quantum communication channel and the two sensor output states are
\begin{equation}\label{eq:induced-states}
 \tau_x:=\cN(\rho_x),\qquad
 \sigma_{\theta,x}:=\cS^\theta(\rho_x)=\Phi^\theta\bigl(\Tr_B\,\Omega(\rho_x)\bigr),\quad \theta\in\{0,1\}.
\end{equation}
We use logarithms to base $2$ throughout, so all rates and exponents are in bits. The model enters the results below only through the states $\tau_x$ and $\sigma_{\theta,x}$: the communication part through the Holevo information of $\{P(x),\tau_x\}$, and the sensing part through the Petz overlap $\Tr[\sigma_{0,x}^{\,s}\sigma_{1,x}^{\,1-s}]$ \cite{Petz}, with the exponent $s$ on the state of hypothesis $0$ (see Eq.\ref{eq:mu} below).

An $(n,M_n)$ code consists of codewords $x^n(m)=(x_1(m),\ldots,x_n(m))\in\cX^n$, $m\in\{1,\ldots,M_n\}$, and a decoding POVM $\{\Lambda_m\}_{m=1}^{M_n}$ on $B^n$. To send the message $m$, the transmitter prepares
\begin{equation}
 \rho_{A^n}(m)=\bigotimes_{i=1}^n\rho_{x_i(m)}
\end{equation}
and uses the interaction $n$ times. The hypothesis $\theta$ is the same in all $n$ uses. Hence the receiver's conditional output is $\tau_{x^n(m)}=\bigotimes_i\tau_{x_i(m)}$, and the conditional sensor states are
\begin{equation}
 \sigma_{\theta,x^n(m)}=\bigotimes_{i=1}^n\sigma_{\theta,x_i(m)}.
\end{equation}
The sensor knows $m$ and performs a binary test $0\leq T_m\leq\one$ on $C'^n$, where $T_m$ means ``decide $\theta=0$.'' The receiver's average decoding error is
\begin{equation}\label{eq:comm-error}
 P_{e,n}^{\rm av}=\frac1{M_n}\sum_{m=1}^{M_n}
 \left[1-\Tr\bigl(\Lambda_m\tau_{x^n(m)}\bigr)\right].
\end{equation}
The sensor makes a type-I error when it decides $\theta=1$ although $\theta=0$, and a type-II error when it decides $\theta=0$ although $\theta=1$. For message $m$ the two error probabilities are
\begin{align}
 \eps_{0,n}(m)&=\Tr\bigl[(\one-T_m)\sigma_{0,x^n(m)}\bigr],\label{eq:eps0}\\
 \eps_{1,n}(m)&=\Tr\bigl[T_m\sigma_{1,x^n(m)}\bigr].\label{eq:eps1}
\end{align}
We impose a maximal (worst-message) criterion on sensing:
\begin{equation}
 \eps_{\theta,n}^{\max}:=\max_{1\leq m\leq M_n}\eps_{\theta,n}(m),\qquad \theta=0,1.
\end{equation}
A triple $(R,E_0,E_1)$ is achievable if there is a sequence of such codes and tests for which
\begin{align}
 &\liminf_{n\to\infty}\frac1n\log M_n\geq R,\qquad P_{e,n}^{\rm av}\to0,\\
 &\liminf_{n\to\infty}-\frac1n\log\eps_{0,n}^{\max}\geq E_0,
 \quad \liminf_{n\to\infty}-\frac1n\log\eps_{1,n}^{\max}\geq E_1.
\end{align}
The closure of the achievable triples is denoted by $\cR_{\rm A}(\{\rho_x\})$.

The \emph{composition} (or type) of a codeword $x^n=(x_1,\ldots,x_n)\in\cX^n$ is its empirical distribution
\begin{equation}
 P_{x^n}(a)=\frac1n\bigl|\{i:\ x_i=a\}\bigr|,\qquad a\in\cX,
\end{equation}
that is, the fraction of positions at which the letter $a$ is used. A code is a \emph{constant-composition code} if all its codewords have the same composition. Compositions play a central role below: the sensing errors of a codeword depend on the codeword only through its composition (Lemma \ref{lem:fixed-type}), and the communication side can be handled with constant-composition codes.

\begin{remark}[Why the side information matters]
The test $T_m$ is allowed to depend on $m$, because the sensor is assumed to know the codeword. This is the same side-information convention as in the classical problem. If the sensor does not know the message, the sensing problem is different: it must discriminate the averaged states $M_n^{-1}\sum_m\sigma_{\theta,x^n(m)}$, and the results of Sections \ref{sec:hoeffding}--\ref{sec:special} do not apply as stated. This case is treated in Section \ref{sec:noknowledge}.
\end{remark}

\begin{remark}[No joint measurement is needed]
The decoding POVM acts on $B^n$ and the sensor test acts on $C'^n$, and each error probability involves only one of the two marginals. Hence the receiver and the sensor measurements need not be jointly implementable, and the correlations between $B^n$ and $C'^n$ play no role in the analysis below.
\end{remark}


\section{Holevo information and quantum Hoeffding quantity}\label{sec:hoeffding}

For an input distribution $P$ on $\cX$, and input ensemble $\rho=\sum_{x\in \cX}P(x)\rho_x$, define the Holevo information of the induced ensemble by
\begin{equation}\label{eq:holevo}
 \chi(P;\cN,\rho):=S\left(\sum_{x\in\cX}P(x)\tau_x\right)
 -\sum_{x\in\cX}P(x)S(\tau_x),
\end{equation}
where $S(\omega)=-\Tr\omega\log\omega$ is the von Neumann entropy. This is the mutual information $I(X;B)$ of the associated classical--quantum state
\begin{equation}
 \omega_{XB}=\sum_xP(x)|x\rangle\!\langle x|\otimes\tau_x.
\end{equation}
For a fixed signal alphabet and signal-state map, the HSW coding theorem gives reliable communication at every rate strictly below $\chi(P;\cN,\rho)$; a constant-composition version can be used with types converging to $P$ \cite{Holevo,Schumacher,Winter}. In finite dimensions, the standard expurgation argument (discard the half of the messages with the largest error, which costs one bit and at most doubles the error) passes from average to maximal decoding error \cite{CoverThomas}; see also \cite{Winter}, whose proof uses a maximal-code argument. Our analysis only needs average decoding error.

\bigskip

Recall from \eqref{eq:induced-states} that $\sigma_{\theta,x}=\cS^\theta(\rho_x)=\Phi^\theta\bigl(\Tr_B\Omega(\rho_x)\bigr)$ is the state of the sensor output system $C'$ when the input $\rho_x$ is sent into $A$ and the hypothesis is $\theta$.

For $0\leq s<1$, define the Petz overlap function \cite{Petz}
\begin{equation}\label{eq:mu}
 \mu_P(s):=\sum_{x\in\cX}P(x)\log_2\Tr\left[\sigma_{0,x}^{\,s}\sigma_{1,x}^{\,1-s}\right].
\end{equation}
If the support condition needed for finite relative entropies fails, the expressions are interpreted with the usual extended-value conventions; for a clean finite-exponent statement below we assume
\begin{equation}\label{eq:support}
 \supp\sigma_{0,x}\subseteq\supp\sigma_{1,x}\quad\text{for every }x\text{ with }P(x)>0,
\end{equation}
and, where needed for endpoint regularity, the reverse support inclusion as well. The interior $0<s<1$ overlaps are well-defined without this extra endpoint convention.

For a prescribed type-I exponent $r\geq0$, set
\begin{equation}\label{eq:hoe-function}
 H_P(r):=\sup_{0\leq s<1}
 \frac{-sr-\mu_P(s)}{1-s}.
\end{equation}
This is the quantum Hoeffding trade-off: it gives the optimal type-II error exponent when the type-I error is required to decay with exponent at least $r$. The convention throughout is $\Tr(\sigma_{0,x}^{s}\sigma_{1,x}^{1-s})$, with the exponent $s$ on the null-hypothesis state. In the noncommutative case the operator product $\sigma_{0,x}^{s}\sigma_{1,x}^{1-s}$ is in general neither Hermitian nor positive and does not define a density operator, but its trace is non-negative (and positive under \eqref{eq:support}), which is all that enters $\mu_P$.

\begin{lemma}[Fixed-composition quantum Hoeffding bound]\label{lem:fixed-type}
Let $P_n$ be an $n$-type on $\cX$ and let $x^n$ have type $P_n$. Consider the binary test between
\begin{equation}
 \sigma_{0,x^n}=\bigotimes_{i=1}^n\sigma_{0,x_i},\qquad
 \sigma_{1,x^n}=\bigotimes_{i=1}^n\sigma_{1,x_i}.
\end{equation}
For every type-I exponent $r\geq0$ and every $\delta>0$, for all sufficiently large $n$ there exists a test $T_{x^n}$ (declaring hypothesis $0$ when it accepts) such that
\begin{align}
 -\frac1n\log\Tr[(\one-T_{x^n})\sigma_{0,x^n}]&\geq r-\delta,\label{eq:fixed-alpha}\\
 -\frac1n\log\Tr[T_{x^n}\sigma_{1,x^n}]&\geq H_{P_n}(r)-\delta.\label{eq:fixed-beta}
\end{align}
The bounds depend on $x^n$ only through its type. Hence tests can be chosen for every codeword of a constant-composition code with the same two bounds.
\end{lemma}

\begin{proof}
Write $\sigma_\theta:=\sigma_{\theta,x^n}$. We use the quantum Chernoff inequality of Audenaert et al.\ \cite{ACMBV}, as in Hayashi's proof of the direct part of the i.i.d.\ Hoeffding bound \cite{HayashiPRA}: for positive operators $A,B$ and $0\leq s\leq1$,
\begin{equation}
 \Tr A^sB^{1-s}\ \geq\ \Tr[A(\one-\Pi)]+\Tr[B\,\Pi],
\end{equation}
where $\Pi$ is the projector onto the positive part of $A-B$. Take $A=\sigma_0$ and $B=2^{nt}\sigma_1$ with $t\in\mathbb R$, and let $T$ be the corresponding projector (accept hypothesis $0$ on the positive part of $\sigma_0-2^{nt}\sigma_1$). The overlap factorizes over tensor factors, and grouping equal letters gives
\begin{equation}
 \Tr\sigma_0^s\sigma_1^{1-s}=\prod_{i=1}^n\Tr\bigl[\sigma_{0,x_i}^s\sigma_{1,x_i}^{1-s}\bigr]=2^{n\mu_{P_n}(s)},
\end{equation}
which depends on $x^n$ only through its type. Hence, for every $s\in[0,1)$ and $t\in\mathbb R$,
\begin{equation}
 \Tr[(\one-T)\sigma_0]\leq2^{\,n[(1-s)t+\mu_{P_n}(s)]},\qquad
 \Tr[T\sigma_1]\leq2^{\,n[-st+\mu_{P_n}(s)]}.
\end{equation}
Choose $t=-(r+\mu_{P_n}(s))/(1-s)$. The type-I error is then at most $2^{-nr}$ and the type-II error is at most $2^{-n\,g_{P_n}(s)}$, where $g_P(s):=(-sr-\mu_P(s))/(1-s)$. Finally pick $s=s_n$ with $g_{P_n}(s_n)\geq H_{P_n}(r)-\delta$ (note that $H_{P_n}(r)<\infty$ by \eqref{eq:support}). This gives \eqref{eq:fixed-alpha}--\eqref{eq:fixed-beta}, in fact for every $n$. The bounds depend on $x^n$ only through its type, so they hold for every codeword of a constant-composition code.

An alternative route reduces the problem to a commuting one by pinching and then applies the classical Hoeffding bound \cite{Hayashi}. The pinched overlap is at least the Petz overlap by data processing, and showing that it is not larger by more than a polynomial factor is an additional step, which the inequality above avoids.
\end{proof}


\section{Achievable rate--exponent region}\label{sec:achievability}

\begin{lemma}[Constant-composition HSW codes]\label{lem:cc-hsw}
Let $P$ be a distribution on $\cX$ and $0\leq R<\chi(P;\cN,\rho)$. There are types $P_n\to P$ with $\supp P_n\subseteq\supp P$ and codebooks $\cC_n\subseteq T(P_n)$, where $T(P_n)$ is the type class of $P_n$, such that $\liminf_n n^{-1}\log|\cC_n|\geq R$ and the maximal (hence also the average) decoding error tends to zero.
\end{lemma}
\begin{proof}
The HSW theorem is proved by random coding with codewords drawn independently from $P^n$ \cite{Holevo,Schumacher,Winter}: for $R<R'<\chi(P;\cN,\rho)$, the expected average decoding error $\bar e_n$ of a random codebook with $2^{nR'}$ codewords tends to zero. By Hoeffding's inequality \cite{HoeffdingIneq} the type of a random codeword is within $n^{-1/3}$ of $P$ in total variation, except with probability $f_n\to0$. Hence some codebook has both $\bar e_n$ and the fraction of atypical codewords at most $f_n':=\bar e_n+f_n\to0$. Discard the atypical codewords, and then the half of the remaining ones with the largest error. What is left has maximal error at most $2f_n'/(1-f_n')\to0$ and still has at least $2^{nR'}(1-f_n')/2$ codewords. All remaining types lie within $n^{-1/3}$ of $P$ and in $\supp P$, and there are at most $(n+1)^{|\cX|}$ of them, so one type class contains a subcode of size at least $2^{nR'}(1-f_n')/(2(n+1)^{|\cX|})$. Its maximal error is at most that of the whole code, and its rate is at least $R'-o(1)\geq R$.
\end{proof}

\begin{theorem}[Achievable region]\label{thm:main}
Fix a finite alphabet $\cX$, signal states $\{\rho_x\}_{x\in\cX}$, and the common-joint-channel model of Section \ref{sec:model}. Let $P$ be any probability distribution on $\cX$. For every type-I exponent $r\geq0$ and every rate
\begin{equation}
 0\leq R<\chi(P;\cN,\rho),
\end{equation}
there exists a sequence of constant-composition codes with types $P_n\to P$, reliable communication, and message-dependent sensor tests such that
\begin{align}
 \liminf_{n\to\infty}-\frac1n\log\eps_{0,n}^{\max}&\geq r,\\
 \liminf_{n\to\infty}-\frac1n\log\eps_{1,n}^{\max}&\geq H_P(r).
\end{align}
Consequently, the following region is achievable:
\begin{equation}\label{eq:inner}
\left\{\begin{array}{l}
 R<\chi(P;\cN,\rho),\\
 0\leq E_0\leq r,\\
 0\leq E_1\leq H_P(r),
\end{array}\right.
\end{equation}
for some input distribution $P$ and some $r\geq0$. Boundary points are included in the closure.
\end{theorem}

\begin{proof}
Fix $P$ and $R<\chi(P;\cN,\rho)$. By Lemma \ref{lem:cc-hsw} there are types $P_n\to P$ with $\supp P_n\subseteq\supp P$ and codebooks $\cC_n\subseteq T(P_n)$ with $\liminf n^{-1}\log|\cC_n|\geq R$ and maximal, hence average, decoding error tending to zero. Here $T(P_n)$ denotes the type class of $P_n$.

For each codeword $x^n(m)\in\cC_n$, apply Lemma \ref{lem:fixed-type} to the sensor state pair $\sigma_{0,x^n(m)}$, $\sigma_{1,x^n(m)}$, using the same parameter $r$. Since every codeword has type $P_n$, the bounds in the lemma are uniform in $m$. Thus
\begin{equation}
 \eps_{0,n}^{\max}\leq 2^{-n(r-o(1))},\qquad
 \eps_{1,n}^{\max}\leq 2^{-n(H_{P_n}(r)-o(1))}.
\end{equation}
Moreover $H_{P_n}(r)\to H_P(r)$. Indeed, put $g_P(s):=(-sr-\mu_P(s))/(1-s)$ and $\mu_x(s):=\log\Tr[\sigma_{0,x}^s\sigma_{1,x}^{1-s}]$. Then $g_{P_n}(s)-g_P(s)=-\sum_x(P_n(x)-P(x))\,\mu_x(s)/(1-s)$, and $0\leq-\mu_x(s)/(1-s)\leq D(\sigma_{0,x}\Vert\sigma_{1,x})<\infty$ for $x\in\supp P$, because $\mu_x$ is convex with $\mu_x(1)=0$ \cite{ACMBV} and by \eqref{eq:support}. Hence $g_{P_n}\to g_P$ uniformly in $s\in[0,1)$, and therefore $H_{P_n}(r)\to H_P(r)$. Communication and sensing tests act on different output systems, and the sensor tests are allowed to depend on the message. There is therefore no requirement that the receiver and sensor measurements be jointly implementable. This proves the theorem.
\end{proof}


\section{Converse and exact characterization for the model}\label{sec:converse}

We now prove a converse that matches the achievability result of Theorem~\ref{thm:main}, for the operational model of Section~\ref{sec:model}. The argument is specific to product-state codewords from the fixed finite alphabet and to the maximal sensing-error criterion. It does not require the code to have constant composition initially: a polynomial type-counting argument extracts a large constant-composition subcode.

\begin{lemma}[Holevo bound for a constant-composition code]\label{lem:cc-holevo}
Suppose all codewords in an $(n,M)$ code have the same type $P_n$. For the induced classical--quantum channel $x\mapsto\tau_x$, its average decoding error $p_e$ satisfies
\begin{equation}
 (1-p_e)\log M-h_2(p_e)\leq n\chi(P_n;\cN,\rho),
\end{equation}
where $h_2$ is the binary entropy.
\end{lemma}
\begin{proof}
Let $X$ be uniform on the message set and let $B^n$ be the receiver output. Fano's inequality and data processing for the decoding measurement give
\begin{equation}
 (1-p_e)\log M-h_2(p_e)\leq I(X;B^n)_\omega
 =S(\bar\tau_{B^n})-\frac1M\sum_m S(\tau_{x^n(m)}).
\end{equation}
Write $\bar\tau_{B_i}=M^{-1}\sum_m\tau_{x_i(m)}$ and let $P_{n,i}$ be the empirical distribution of letters in coordinate $i$ across the codebook. Subadditivity of entropy and the product form of every conditional output imply
\begin{equation}
 I(X;B^n)\leq\sum_{i=1}^n\left[S(\bar\tau_{B_i})-\sum_xP_{n,i}(x)S(\tau_x)\right]
 =\sum_{i=1}^n\chi(P_{n,i};\cN,\rho).
\end{equation}
Since every codeword has type $P_n$, one has $n^{-1}\sum_iP_{n,i}=P_n$. The Holevo information is concave in its input distribution, hence the last sum is at most $n\chi(P_n;\cN,\rho)$. This proves the claim.
\end{proof}

\begin{lemma}[Hoeffding converse for a fixed type]\label{lem:cc-hoeffding-converse}
Let $P_n\to P$ be types and let $x^n$ have type $P_n$. For any sequence of binary tests $T_n$ between $\sigma_{0,x^n}$ and $\sigma_{1,x^n}$, if
\begin{equation}
 \liminf_n-\frac1n\log\alpha_n\geq r,
 \qquad \alpha_n=\Tr[(\one-T_n)\sigma_{0,x^n}],
\end{equation}
then
\begin{equation}
 \limsup_n-\frac1n\log\beta_n\leq H_P(r),
 \qquad \beta_n=\Tr[T_n\sigma_{1,x^n}],
\end{equation}
with the usual one-sided limiting interpretation at endpoint values of $r$.
\end{lemma}
\begin{proof}
Regrouping tensor factors shows that the pair is
\begin{equation}
 \bigotimes_x\sigma_{0,x}^{\otimes nP_n(x)}\quad\text{versus}\quad
 \bigotimes_x\sigma_{1,x}^{\otimes nP_n(x)}.
\end{equation}
The quantum Hoeffding converse of Nagaoka \cite{Nagaoka}, stated for i.i.d.\ states, extends to products of non-identical states \cite[Theorem~11]{ChengHsiehTomamichel}. It therefore applies to this finite family of tensor-power blocks. Its normalized Petz log-moment function converges to $\mu_P(s)$ for each $0\leq s<1$, and gives precisely the upper bound $H_P(r)$ on the type-II exponent under a type-I exponent constraint $r$. The result is invariant under permutations of $x^n$, so it is uniform over all sequences of type $P_n$. The matching direct part is Lemma \ref{lem:fixed-type}; for i.i.d.\ states it is due to Hayashi \cite{HayashiPRA}.
\end{proof}

\begin{theorem}[Converse]\label{thm:converse}
Consider any sequence of codes in the model of Section~\ref{sec:model}, with codewords in $\cX^n$ encoded as product signal states, average decoding error tending to zero, and maximal sensing-error exponents at least $(E_0,E_1)$. Then there exists a probability distribution $P$ on $\cX$ such that $R\leq\chi(P;\cN,\rho)$. If $E_0>0$, then $E_1\leq H_P(E_0)$; more generally the bound is $E_1\leq\lim_{r\uparrow E_0}H_P(r)$. If $E_0=0$, this converse imposes no finite upper bound on $E_1$. Consequently, at continuity points, the region is the closure of the union over $P$ of the vertical ray $\{(R,0,E_1):R\leq\chi(P;\cN,\rho), E_1\geq0\}$ and
\begin{equation}
 \bigcup_{r>0}\left\{(R,E_0,E_1):\ R\leq\chi(P;\cN,\rho),\ 0\leq E_0\leq r,\ 0\leq E_1\leq H_P(r)\right\}.
\end{equation}
\end{theorem}
\begin{proof}
For each blocklength, first discard messages whose individual decoding error exceeds $\sqrt{P_{e,n}^{\rm av}}$ (if $P_{e,n}^{\rm av}=0$, discard none). Markov's inequality shows that the retained set has at least $M_n(1-\sqrt{P_{e,n}^{\rm av}})$ messages, and every retained message has decoding error at most $\sqrt{P_{e,n}^{\rm av}}$. Partition this retained set according to type. There are at most $(n+1)^{|\cX|}$ types, so one type class contains a subcode $\cC'_n$ of size at least $M_n(1-\sqrt{P_{e,n}^{\rm av}})/(n+1)^{|\cX|}$. Its rate differs from the original rate by $o(1)$, and its average decoding error is at most $\sqrt{P_{e,n}^{\rm av}}\to0$. Denote its common type by $P_n$. Passing to a subsequence, compactness of the probability simplex gives $P_n\to P$.

Apply Lemma~\ref{lem:cc-holevo} to $\cC'_n$. Fano's inequality and $p_{e,n}'\to0$ yield
\begin{equation}
 \limsup_n\frac1n\log|\cC'_n|\leq\lim_n\chi(P_n;\cN,\rho)
 =\chi(P;\cN,\rho),
\end{equation}
where continuity follows because the alphabet and output spaces are finite dimensional. This proves the communication-rate bound.

For sensing, the case $E_0=0$ gives no finite converse bound on $E_1$: the constant test $T_{m_n}=0$ (always decide hypothesis $1$) has type-I error $1$ and type-II error $0$. Now suppose $E_0>0$. Choose any one message $m_n$ from $\cC'_n$ at each blocklength and use its sensor test $T_{m_n}$. The maximal-error assumptions imply that its two errors obey
\begin{equation}
 \liminf_n-\frac1n\log\alpha_n(m_n)\geq E_0,
 \qquad
 \liminf_n-\frac1n\log\beta_n(m_n)\geq E_1.
\end{equation}
The chosen codeword has type $P_n$. Lemma~\ref{lem:cc-hoeffding-converse}, applied first with any $0<r<E_0$ and then with $r\uparrow E_0$, gives
\begin{equation}
 E_1\leq\lim_{r\uparrow E_0}H_P(r) = H_P(E_0), 
\end{equation}
where equality follows by continuity of the convex finite
function $H_P$ on $(0,+\infty)$. This establishes the converse. Combining it with Theorem~\ref{thm:main} proves the stated characterization (with closure at the boundary).
\end{proof}

\begin{remark}[Scope of the converse]
The type-subcode reduction is possible because the encoder uses a fixed finite alphabet and product signal states. It does not apply directly to arbitrary entangled states $\rho_{A^n}(m)$, for which there is no single-letter type. Thus the theorem is a complete result for the stated restricted model, not for the unrestricted classical capacity of a general quantum channel with arbitrary block encodings.
\end{remark}


\section{A composition-constrained communication reliability converse}
\label{sec:dalai-winter}

The converse of Theorem \ref{thm:converse} bounds the communication \emph{rate}. It says nothing about how fast the receiver's decoding error can decay with the block length $n$. In this section we add a bound on that \emph{error exponent}, and we obtain it for the same codewords that meet the sensing requirements. The link between the two tasks is the composition of the codewords.

Recall from Section \ref{subsec:codes} the composition $P_{x^n}$ of a codeword and the notion of a constant-composition code. By Lemma \ref{lem:fixed-type}, the Hoeffding exponents of the sensor test of a codeword depend on the codeword only through its composition. On the communication side, the sphere-packing bound of Dalai and Winter \cite{DalaiWinter} is a statement about constant-composition codes. Hence one and the same composition $P$ controls both the sensing exponents and the receiver's reliability bound, and this is what Proposition \ref{prop:dalai-winter-joint} below exploits.

\bigskip

For a probability distribution $P$ on $\cX$ and a parameter $\lambda\geq0$, define
\begin{equation}\label{eq:cc-gallager}
 E_{0}^{\rm cc}(\lambda,P)
 :=\min_{F\in\fS(\cH_B)}
 \left\{-(1+\lambda)\sum_{x\in\cX}P(x)
 \log\Tr\left[\tau_x^{\,1/(1+\lambda)}
 F^{\,\lambda/(1+\lambda)}\right]\right\},
\end{equation}
where $F$ ranges over density operators on the receiver output space $\cH_B$. The corresponding composition-constrained sphere-packing function is
\begin{equation}\label{eq:cc-sphere-packing}
 E_{\rm sp}^{\rm cc}(R,P)
 :=\sup_{\lambda\geq0}
 \left\{E_{0}^{\rm cc}(\lambda,P)-\lambda R\right\}.
\end{equation}
The auxiliary state $F$ acts as a reference output state, and it is optimized \emph{after} the composition $P$ has been fixed. The order of optimization matters. In the unconstrained cq sphere-packing bound of Dalai \cite{Dalai}, the corresponding function is further maximized over $P$ \cite{DalaiWinter}. That bounds the exponent of the best code at rate $R$ over all compositions, but it loses track of which composition this code uses, so it cannot be tied to the sensor Hoeffding function $H_P$. For commuting $\tau_x$, $E_{\rm sp}^{\rm cc}$ reduces to the classical constant-composition sphere-packing exponent \cite{DalaiWinter,CsiszarKorner}.

For $R>0$, let $E(R,P)$ be the asymptotic optimal maximum-error exponent of codes for the cq channel $x\mapsto\tau_x$ with rates at least $R$ and compositions $P_n\to P$. Dalai and Winter's theorem is formulated for the maximum decoding error and constant-composition codes \cite[Theorem~1]{DalaiWinter}. It states that for every $R>0$, every $P$ and every $0<\varepsilon<R$,
\begin{equation}\label{eq:DW-bound}
 E(R,P)\leq E_{\rm sp}^{\rm cc}(R-\varepsilon,P).
\end{equation}

\begin{proposition}[Joint composition-constrained converse]
\label{prop:dalai-winter-joint}
Consider a sequence of codes for the model of Section \ref{sec:model} with codewords in $\cX^n$, product
signal-state encoding, average receiver decoding error $p_n:=P_{e,n}^{\rm av}\to0$ (see \eqref{eq:comm-error}; $M_n$ denotes the number of messages of the $n$th code), and
maximal sensor errors satisfying the exponent requirements $(E_0,E_1)$.
Suppose the communication reliability exponent
\begin{equation}
 E_{\rm c}:=\liminf_{n\to\infty}-\frac1n\log p_n
\end{equation}
is considered. For every fixed $a\in(0,1)$, there is a subsequence and a
limiting composition $P_a$ such that
\begin{align}
 R&\leq\chi(P_a;\cN,\rho),\label{eq:joint-sp-rate}\\
 E_1&\leq H_{P_a}(E_0),\qquad E_0>0,
 \label{eq:joint-sp-sense}
\end{align}
at continuity points of $H_{P_a}$ (with the one-sided interpretation
stated in Theorem~\ref{thm:converse}), and, for every
$0<\varepsilon<R$,
\begin{equation}\label{eq:joint-sp-comm}
 a E_{\rm c}\leq
 E_{\rm sp}^{\rm cc}(R-\varepsilon,P_a).
\end{equation}
Thus the rate, sensor exponent, and communication reliability constraint
are governed by one and the same limiting composition $P_a$.

If the original code sequence is itself constant-composition with types
$P_n\to P$, then the stronger bound holds without the factor $a$:
\begin{equation}
 E_{\rm c}\leq E_{\rm sp}^{\rm cc}(R-\varepsilon,P),
 \qquad 0<\varepsilon<R.
\end{equation}
\end{proposition}

\begin{proof}
Fix $a\in(0,1)$. For each blocklength, discard every message whose
individual receiver decoding error exceeds $p_n^a$. Here $p_n=P_{e,n}^{\rm av}$ is the average receiver decoding error of the $n$th code and $a\in(0,1)$ is the fixed parameter in the statement. Since $p_n<1$ we have $p_n^a>p_n$, so the threshold $p_n^a$ lies above the average error, and it still decays exponentially, at rate $aE_{\rm c}$. By Markov's inequality, the fraction discarded is at most $p_n/p_n^{a}=p_n^{1-a}$, which tends to zero. Every
remaining message therefore has individual decoding error at most $p_n^a$.
Partition the retained messages according to their empirical input type.
There are at most $(n+1)^{|\cX|}$ types, so one type class contains a
subcode whose size is at least
\begin{equation}
 \frac{M_n(1-p_n^{1-a})}{(n+1)^{|\cX|}}.
\end{equation}
Here $M_n$ is the number of messages of the $n$th code, and $M_n(1-p_n^{1-a})$ is a lower bound on the number of retained messages.
The rate loss is $o(1)$, the subcode has a common type $P_n$, and its maximum
receiver error is at most $p_n^a$. Passing to a subsequence, compactness of
the probability simplex gives $P_n\to P_a$.

Apply the constant-composition Holevo--Fano argument of
Lemma~\ref{lem:cc-holevo} to this subcode. Its average error tends to zero,
so its rate is at most $\chi(P_a;\cN,\rho)$ in the limit. Since sensing
errors are maximal over all messages, restricting to this subcode preserves
the sensor exponent requirements. The fixed-composition quantum Hoeffding
converse, Lemma~\ref{lem:cc-hoeffding-converse}, therefore gives
\eqref{eq:joint-sp-sense} with this same $P_a$.

It remains to apply Dalai--Winter argument \cite{DalaiWinter}. The subcode is a constant-composition
code for the receiver cq channel $x\mapsto\tau_x$, with composition
$P_n\to P_a$ and rate at least $R-o(1)$. Its maximum decoding error is no
larger than $p_n^a$. Hence the exponent of its maximum error is at least $aE_{\rm c}$. Fix $0<\varepsilon<R$. For all large $n$ the subcode has rate at least $R-\varepsilon/2$, so the definition of $E(\cdot,P_a)$ and \eqref{eq:DW-bound}, applied with $R-\varepsilon/2$ in place of $R$ and slack $\varepsilon/2<R-\varepsilon/2$, give
\begin{equation}
 aE_{\rm c}\leq E(R-\varepsilon/2,P_a)
 \leq E_{\rm sp}^{\rm cc}(R-\varepsilon,P_a),
\end{equation}
which proves \eqref{eq:joint-sp-comm}. If the original code sequence is
already constant-composition, expurgation at threshold $p_n^a$ preserves
that composition, and the same argument applies for every $a<1$ with the
same limiting $P$. Letting $a\uparrow1$ gives the last assertion.
\end{proof}

\begin{remark}
The ordinary Dalai \cite{Dalai} sphere-packing expression maximizes over input
compositions and therefore loses the link between the receiver and sensor
parts of the model of Section \ref{sec:model}. The Dalai--Winter \cite{DalaiWinter} expression retains the prescribed
composition through the minimization over the auxiliary state $F$ in
\eqref{eq:cc-gallager}. This is precisely what permits
\eqref{eq:joint-sp-rate}--\eqref{eq:joint-sp-comm} to use the same $P_a$ as
the sensor Hoeffding function $H_{P_a}$.

The result is a converse for the four-tuple
$(R,E_{\rm c},E_0,E_1)$; an achievability counterpart with the same sensing part is Theorem \ref{thm:simultaneous} below. The sphere-packing bound does not generally coincide with the true reliability
function. It is an upper bound on the best possible communication error
exponent. The rate bound from Holevo--Fano remains necessary and is not
replaced by this reliability bound.
\end{remark}


\section{Simultaneous reliability and sensing achievability}
\label{sec:simultaneous-achievability}

Proposition~\ref{prop:dalai-winter-joint} is a converse for arbitrary finite-dimensional cq receiver outputs. In this section we prove the matching type of \emph{achievability} statement: a positive receiver error exponent can be attained by constant-composition codes whose sensor exponents lie on the Hoeffding boundary $H_P$ of the same composition $P$. We first treat arbitrary, possibly noncommuting, receiver states $\tau_x$ (Section~\ref{subsec:sim-general}), and then discuss the case of commuting receiver outputs as a special case in which a sharper exponent is available (Section~\ref{subsec:sim-commuting}). The sensor states $\sigma_{0,x},\sigma_{1,x}$ are never required to commute, in either case. 

\subsection{Arbitrary receiver outputs}\label{subsec:sim-general}

For a distribution $P$ on $\cX$ put $\tau_P:=\sum_xP(x)\tau_x$ and, for $0\leq s\leq1$,
\begin{equation}\label{eq:phiP}
 \varphi_P(s):=\log\sum_{x\in\cX}P(x)\,\Tr\bigl[\tau_x^{\,1-s}\,\tau_P^{\,s}\bigr],
 \qquad
 E_{\rm H}(R,P):=\max_{0\leq s\leq1}\bigl\{-sR-\varphi_P(s)\bigr\}.
\end{equation}
Since $\Tr[\tau_x^{1-s}\tau_P^s]\leq1$, one has $\varphi_P\leq0$. Each term $s\mapsto\log\Tr[\tau_x^{1-s}\tau_P^s]$ is convex (log-convexity of the Petz overlap in $s$), hence so is $\varphi_P$. Moreover $\varphi_P(0)=0$ and $\varphi_P'(0)=-\sum_xP(x)D(\tau_x\Vert\tau_P)=-\chi(P;\cN,\rho)$. Therefore
\begin{equation}\label{eq:EH-positive}
 E_{\rm H}(R,P)>0\quad\Longleftrightarrow\quad R<\chi(P;\cN,\rho).
\end{equation}
Indeed, for $R<\chi$ the function $s\mapsto-sR-\varphi_P(s)$ equals $s(\chi-R)+o(s)>0$ for small $s>0$, and for $R\geq\chi$ convexity gives $\varphi_P(s)\geq-s\chi$, so that $-sR-\varphi_P(s)\leq s(\chi-R)\leq0$.

The quantity $E_{\rm H}$ is the random-coding exponent of Hayashi \cite{HayashiPRA}, which he derived from the Hayashi--Nagaoka inequality \cite{HayashiNagaoka}. It is used through the following lemma, which states the bound for every parameter $s\in[0,1]$; optimizing over $s$ gives the exponent $E_{\rm H}(R,P)$ of \eqref{eq:phiP}.

\begin{lemma}[i.i.d.\ random coding {\cite{HayashiPRA,HayashiNagaoka}}]\label{lem:hayashi-rc}
Let $P$ be a distribution on $\cX$, $R\geq0$, and $M_n=\lceil2^{nR}\rceil$. Draw $M_n$ codewords independently from $P^n$ and use the Hayashi--Nagaoka decoder built from the codebook. Then the expected average decoding error satisfies, for every $s\in[0,1]$,
\begin{equation}
 \mathbb E\,p_{e}^{\rm av}\;\leq\;c\;2^{-n(-sR-\varphi_P(s))},
\end{equation}
with an absolute constant $c$. Optimizing over $s$, $\mathbb E\,p_e^{\rm av}\leq c\,2^{-nE_{\rm H}(R,P)}$.
\end{lemma}

\begin{theorem}[Simultaneous achievability for arbitrary receiver outputs]
\label{thm:simultaneous}
Let $\{\tau_x\}_{x\in\cX}$ be arbitrary receiver output states, and let $\sigma_{\theta,x}$ be arbitrary sensor states satisfying \eqref{eq:support}. Fix a composition $P$ and a rate $0\leq R<\chi(P;\cN,\rho)$. For every $r\geq0$, every $E_{\rm c}<E_{\rm H}(R,P)$ and every pair $(E_0,E_1)$ with
\begin{equation}
 0\leq E_0\leq r,\qquad 0\leq E_1\leq H_P(r),
\end{equation}
the quadruple $(R,E_{\rm c},E_0,E_1)$ is achievable in the following strong sense: there are constant-composition product-state codes, with types $P_n\to P$, such that the \emph{maximum} receiver decoding error has exponent at least $E_{\rm c}$, while the maximal sensor type-I and type-II errors have exponents at least $E_0$ and $E_1$. Boundary values are understood in the closure. By \eqref{eq:EH-positive}, $E_{\rm c}>0$ is possible for every rate below $\chi(P;\cN,\rho)$.
\end{theorem}

\begin{proof}
Fix $E_{\rm c}<E_{\rm H}(R,P)$ and choose $s\in(0,1]$ with $E':=-sR-\varphi_P(s)>E_{\rm c}$.

\emph{Random code.} Draw $M_n=\lceil2^{nR}\rceil$ codewords i.i.d.\ from $P^n$. Let $F_n$ be the fraction of codewords whose type differs from $P$ by more than $n^{-1/3}$ in total variation; $\mathbb E F_n=f_n:=P^n(\text{atypical})\leq2|\cX|\,2^{-c'n^{1/3}}\to0$ by Hoeffding's inequality \cite{HoeffdingIneq}. A codeword drawn from $P^n$ never uses a letter outside $\supp P$. By Lemma~\ref{lem:hayashi-rc}, $\mathbb E\,p_e^{\rm av}\leq c\,2^{-nE'}$. By Markov's inequality, each of the events $\{p_e^{\rm av}\leq4c\,2^{-nE'}\}$ and $\{F_n\leq4f_n\}$ fails with probability less than $1/4$, so some codebook satisfies both.

\emph{Expurgation.} Discard the atypical messages; for large $n$ at least $M_n/2$ messages remain, and the average error of the retained messages is at most $2\cdot4c\,2^{-nE'}=:\bar p_n$. Then discard every retained message whose individual error exceeds $2\bar p_n$; by Markov's inequality at least half of the retained messages survive. Whenever a message is discarded, its decoding operator is added to that of a surviving message, so that the decoder remains a POVM and no surviving error increases. The surviving set has at least $M_n/4$ messages, all codewords have types within $n^{-1/3}$ of $P$, and every individual decoding error is at most $2\bar p_n=2^{-n(E'-o(1))}$.

\emph{Constant composition.} There are at most $(n+1)^{|\cX|}$ types. Keeping the largest type class among the surviving codewords gives a code of size at least $M_n/(4(n+1)^{|\cX|})$, with a single type $P_n$ satisfying $\|P_n-P\|_1\leq n^{-1/3}$. The rate loss is $o(1)$ and the maximum decoding error is at most $2^{-n(E'-o(1))}$, which has exponent at least $E'>E_{\rm c}$.

\emph{Sensing.} For each codeword $x^n(m)$ apply the fixed-type test of Lemma~\ref{lem:fixed-type} to $\sigma_{0,x^n(m)}$ versus $\sigma_{1,x^n(m)}$, with parameter $r$. All codewords have type $P_n\to P$, so the bounds are uniform in $m$, with exponents $r$ and $H_{P_n}(r)\to H_P(r)$ (see the proof of Theorem~\ref{thm:main}). The receiver measurement and the sensor tests act on different output systems, and the sensor knows the message, so the two constructions need no compatibility condition on their measurements.
\end{proof}

\begin{remark}[Modularity]
The proof uses the communication side only through the statement ``the i.i.d.\ $P^n$ ensemble has expected average error at most $2^{-n(E-o(1))}$''. Any exponent of this type, for the prescribed $P$, can replace $E_{\rm H}(R,P)$ in Theorem~\ref{thm:simultaneous}: for instance the Burnashev--Holevo exponent for pure receiver states \cite{BurnashevHolevo}, or a lower bound on the reliability function in the form of Li and Yang \cite{LiYang} whenever it is available for a prescribed input distribution. We do not claim that $E_{\rm H}$ is tight.
\end{remark}

\begin{corollary}[Inner and outer bound with the same sensing part]\label{cor:sandwich}
For every $P$, $0<R<\chi(P;\cN,\rho)$ and $0<\varepsilon<R$,
\begin{equation}
 E_{\rm H}(R,P)\;\leq\;E_{\rm sp}^{\rm cc}(R-\varepsilon,P).
\end{equation}
Hence, for constant-composition codes with composition $P$, the achievable quadruples of Theorem~\ref{thm:simultaneous} and the necessary conditions of Proposition~\ref{prop:dalai-winter-joint} have the same rate bound $R\leq\chi(P)$ and the same sensing part $E_1\leq H_P(E_0)$. They differ only in the communication exponent, which lies between $E_{\rm H}(R,P)$ and $E_{\rm sp}^{\rm cc}(R,P)$.
\end{corollary}

\begin{proof}
The codes of Theorem~\ref{thm:simultaneous} are constant-composition codes with composition $P_n\to P$, rate at least $R-o(1)$, and maximum error exponent at least $E_{\rm c}$ for every $E_{\rm c}<E_{\rm H}(R,P)$. The Dalai--Winter bound \eqref{eq:DW-bound}, applied as in the proof of Proposition~\ref{prop:dalai-winter-joint}, gives $E_{\rm c}\leq E_{\rm sp}^{\rm cc}(R-\varepsilon,P)$.
\end{proof}


\subsection{Commuting receiver outputs}\label{subsec:sim-commuting}

Assume now that the receiver states are jointly diagonalizable, so that there is an orthonormal basis $\{|y\rangle\}_{y\in\mathcal Y}$ of $\cH_B$ with
\begin{equation}
 \tau_x=\sum_{y\in\mathcal Y}W(y|x)\,|y\rangle\langle y|,\qquad x\in\cX.
\end{equation}
The receiver's cq channel is then the classical Discrete Memoryless Channel (DMC) $W:\cX\to\mathcal P(\mathcal Y)$, and $\chi(P;\cN,\rho)=I(P,W)$. Theorem~\ref{thm:simultaneous} applies unchanged. Its exponent becomes
\begin{align}
  E_{\rm H}(R,P)&=\max_{0\leq s\leq1}\{-sR-\varphi_P(s)\},\\
 \varphi_P(s)&=\log\sum_{x,y}P(x)\,W(y|x)^{1-s}\,\bar W(y)^{s},\quad \bar W:=\sum_xP(x)W(\cdot|x),
\end{align}
the classical i.i.d.-ensemble random-coding exponent obtained from the same hypothesis-testing argument. In the commuting case the constant-composition ensemble gives a sharper exponent. Define the conditional divergence $D(V\Vert W\mid P):=\sum_xP(x)D(V(\cdot|x)\Vert W(\cdot|x))$ for a stochastic matrix $V:\cX\to\mathcal P(\mathcal Y)$, and
\begin{equation}
 I(P,V):=\sum_{x,y}P(x)V(y|x)\log\frac{V(y|x)}{\sum_{x'}P(x')V(y|x')}.
\end{equation}
The constant-composition random-coding exponent is
\begin{equation}\label{eq:cc-random-coding}
 E_{\rm rc}^{\rm cc}(R,P)
 :=\min_{V:\cX\to\mathcal P(\mathcal Y)}
 \left\{D(V\Vert W\mid P)+[I(P,V)-R]^+\right\},
\end{equation}
with $[u]^+=\max\{u,0\}$. This is the standard type-enumeration exponent for a DMC with prescribed composition \cite{CsiszarKorner}.

\begin{theorem}[Commuting receiver outputs: sharper exponent]
\label{thm:simultaneous-commuting}
Suppose the receiver output states $\{\tau_x\}$ commute. Then the conclusion of Theorem~\ref{thm:simultaneous} holds for every
\begin{equation}
 E_{\rm c}<\max\bigl\{E_{\rm rc}^{\rm cc}(R,P),\,E_{\rm H}(R,P)\bigr\}.
\end{equation}
\end{theorem}

\begin{proof}
For $E_{\rm c}<E_{\rm H}(R,P)$ this is Theorem~\ref{thm:simultaneous}. Let now $E_{\rm c}<E_{\rm rc}^{\rm cc}(R,P)$. Choose types $P_n\to P$. For a rate $R'>R$ sufficiently close to $R$, constant-composition random coding for the DMC $W$ gives codes contained in $T(P_n)$ with average decoding error at most
\begin{equation}
 \overline p_n\leq2^{-n(E_{\rm rc}^{\rm cc}(R',P)-o(1))}.
\end{equation}
Here we use the standard constant-composition random-coding bound; the continuity of the finite-alphabet expression in $(R,P)$ permits $R'\downarrow R$ and $P_n\to P$. Expurgate messages whose individual decoding error exceeds $2\overline p_n$. At least half of the messages remain, the rate loss is $o(1)$, and the maximum receiver error of the expurgated code is at most $2\overline p_n$. Expurgation does not change the composition of any codeword. By choosing $R'$ close enough to $R$ and the exponent slack small enough, the maximum receiver error exponent is at least $E_{\rm c}$. The sensing part is exactly as in the proof of Theorem~\ref{thm:simultaneous}: the fixed-type test of Lemma~\ref{lem:fixed-type} is applied to each retained codeword, all of which have type $P_n$.
\end{proof}

\begin{remark}[Commuting versus noncommuting]
Theorems~\ref{thm:simultaneous} and \ref{thm:simultaneous-commuting} have the same sensing part and the same rate condition. They differ only in the communication exponent.

In the commuting case the best exponent available here is $\max\{E_{\rm rc}^{\rm cc},E_{\rm H}\}$. 
The generalization to noncommuting $\tau_x$ costs exactly the passage from $E_{\rm rc}^{\rm cc}$ to the i.i.d.-ensemble exponent $E_{\rm H}$, because the proof of Theorem~\ref{thm:simultaneous} needs only an i.i.d.\ ensemble followed by type expurgation, while the sharper classical exponent uses a constant-composition ensemble.

What is missing for noncommuting $\tau_x$ is a constant-composition random-coding exponent for cq channels at prescribed $P$ that would reduce to $E_{\rm rc}^{\rm cc}$ in the commuting case. Dalai and Winter \cite{DalaiWinter} give the matching sphere-packing side at prescribed $P$ (the function $E_{\rm sp}^{\rm cc}$ used in Corollary~\ref{cor:sandwich}); the lower bound of Li and Yang \cite{LiYang} is not stated at prescribed $P$. Until such a bound is available, Corollary~\ref{cor:sandwich} describes what is known in the noncommuting case.
\end{remark}


\section{Special cases}\label{sec:special}

If, for every $x$, the two states $\sigma_{0,x}$ and $\sigma_{1,x}$ commute, they are simultaneously diagonalizable. The sensor discrimination problem then reduces to classical hypothesis testing on their common eigenbasis. Writing their strictly positive eigenvalues as $\lambda_{\theta,x,j}$, the tilted distribution of the letter $x$ is
\begin{equation}\label{eq:tilted}
 w_{x,j}(s)=\frac{\lambda_{0,x,j}^{s}\lambda_{1,x,j}^{1-s}}{\sum_k\lambda_{0,x,k}^{s}\lambda_{1,x,k}^{1-s}},\qquad0\leq s\leq1,
\end{equation}
which is well defined by scalar powers, and the two boundary exponents can be expressed as conditional relative entropies of the tilted distributions, exactly paralleling the classical formula in \cite{WuJoudeh}. Thus the quantum theorem recovers the classical structure whenever the sensor outputs commute.

Write the common eigenbasis distributions as
$p_{\theta,x}=(p_{\theta,x,j})_j$. Then
\begin{equation}
\mu_P(s)=\sum_xP(x)\log_2\sum_j
p_{0,x,j}^{s}p_{1,x,j}^{1-s},
\end{equation}
which is precisely the log-moment function of the classical likelihood
ratio. In particular, the Hoeffding boundary is
\begin{equation}
H_P(r)=\sup_{0\leq s<1}
\frac{-sr-\sum_xP(x)\log_2\sum_j
p_{0,x,j}^{s}p_{1,x,j}^{1-s}}{1-s}.
\end{equation}
Thus the finite-dimensional quantum formula reduces exactly to the
classical constant-composition Hoeffding formula, rather than merely
having an analogous form.

\bigskip

The Hoeffding formulation above requires the type-I error to decay exponentially, at rate at least $E_0>0$. In the Neyman--Pearson (NP) formulation \cite{NeymanPearson}, the type-I error is only required to stay below a fixed constant: the sensor test of every message must satisfy $\eps_{0,n}(m)\leq\delta$ for a fixed $\delta\in(0,1)$ independent of $n$, and the sensor then minimizes the type-II error. Here hypothesis $0$ is the null hypothesis, the type-I error $\eps_{0,n}(m)$ is the probability of wrongly rejecting it, and the type-II error $\eps_{1,n}(m)$ is the probability of missing the alternative. The figure of merit is the type-II exponent $E_{\rm NP}$, defined as in Section \ref{sec:model} but with the type-I requirement replaced by $\eps_{0,n}^{\max}\leq\delta$.

This regime is the limit $r\downarrow0$ of the Hoeffding regime. Under \eqref{eq:support}, $\mu_P$ is convex with $\mu_P(1)=0$ and $\mu_P'(1^-)=\sum_xP(x)D(\sigma_{0,x}\Vert\sigma_{1,x})$, so $-\mu_P(s)/(1-s)$ increases to this value as $s\uparrow1$. Hence $H_P(0)=D_{01}(P)$, where $D_{01}(P):=\sum_xP(x)D(\sigma_{0,x}\Vert\sigma_{1,x})$. Since $H_P$ is a supremum of affine functions of $r$, it is convex and lower semicontinuous, hence continuous at $0$. For any $r>0$ the tests of Theorem \ref{thm:main} have type-I error at most $2^{-n(r-o(1))}\leq\delta$ for large $n$. Letting $r\downarrow0$, the same constant-composition construction gives the achievable pairs
\begin{equation}
 R<\chi(P;\cN,\rho),\qquad
 E_{\rm NP}<D_{01}(P),
\end{equation}
with the boundary included in the closure. For i.i.d.\ sensor states this exponent is optimal by the quantum Stein lemma with its strong converse \cite{OgawaNagaoka}. For fixed-composition products the matching strong converse is proved in Subsection \ref{subsec:fixed-composition-stein} below. The orientation of the relative entropy follows from taking hypothesis $0$ as the null hypothesis and constraining the type-I error under $\sigma_0$.


\subsection{Strong converse and Stein exponent for fixed-composition products}
\label{subsec:fixed-composition-stein}

The preceding discussion shows that $E_{\rm NP}<D_{01}(P)$ is achievable together with every rate $R<\chi(P;\cN,\rho)$. We now show that, for the sensor alone, this cannot be improved at fixed composition, even if the type-I error is only required to stay below a constant $\delta<1$. This is the Stein counterpart of Lemma~\ref{lem:cc-hoeffding-converse}, and it uses the same notation $\alpha_n,\beta_n$ for the two errors of a test. For $q\in(1,2]$, write the Petz R\'enyi divergence as
\[
 D_q(\rho\Vert\sigma):=\frac{1}{q-1}
 \log_2\Tr[\rho^q\sigma^{1-q}],
\]
with the usual support convention. In this subsection we impose the global
support condition
\begin{equation}\label{eq:global-support-stein}
 \supp\sigma_{0,x}\subseteq\supp\sigma_{1,x}
 \qquad\text{for every }x\in\cX.
\end{equation}
This is slightly stronger than \eqref{eq:support}, which is required only for the letters in $\supp P$. It ensures that the R\'enyi divergences remain finite even for letters that occur only a sublinear number of times in a sequence whose type converges to $P$.

\begin{theorem}[Fixed-composition Stein strong converse]
\label{thm:fixed-composition-stein}
Let $x^n$ be any sequence with type $P_n\to P$, and let $T_n$ be a binary
test for $\sigma_{0,x^n}$ versus $\sigma_{1,x^n}$. If its type-I error
satisfies
\[
 \alpha_n:=\Tr[(\one-T_n)\sigma_{0,x^n}]\leq\delta<1
\]
for a constant $\delta$ independent of $n$, and
$\beta_n:=\Tr[T_n\sigma_{1,x^n}]$, then, under
\eqref{eq:global-support-stein},
\[
 \limsup_{n\to\infty}-\frac1n\log_2\beta_n
 \leq D_{01}(P):=\sum_xP(x)D(\sigma_{0,x}\Vert\sigma_{1,x}).
\]
Together with the achievability shown above, this identifies $D_{01}(P)$ as the optimal Stein exponent of fixed-composition products.
\end{theorem}

\begin{proof}
Fix $q\in(1,2]$. Petz R\'enyi data processing under the binary measurement
$\{T_n,\one-T_n\}$ gives
\[
 D_q(\sigma_{0,x^n}\Vert\sigma_{1,x^n})
 \geq \frac{1}{q-1}\log_2\left[
 (1-\alpha_n)^q\beta_n^{1-q}
 +\alpha_n^q(1-\beta_n)^{1-q}\right].
\]
Keeping only the first nonnegative term inside the logarithm yields
\[
 -\frac1n\log_2\beta_n
 \leq \frac1nD_q(\sigma_{0,x^n}\Vert\sigma_{1,x^n})
 +\frac{q}{n(q-1)}\log_2\frac1{1-\delta}.
\]
By additivity of the Petz R\'enyi divergence on tensor products,
\[
 \frac1nD_q(\sigma_{0,x^n}\Vert\sigma_{1,x^n})
 =\sum_xP_n(x)D_q(\sigma_{0,x}\Vert\sigma_{1,x}).
\]
For fixed $q$, take the upper limit as $n\to\infty$ and use
$P_n\to P$. Then let $q\downarrow1$. Under \eqref{eq:global-support-stein},
$D_q(\sigma_{0,x}\Vert\sigma_{1,x})\to
D(\sigma_{0,x}\Vert\sigma_{1,x})$ for every letter. The term containing
$1/n$ vanishes for fixed $q$, and the claimed upper bound follows.

Attainability of $D_{01}(P)$ was shown in the preceding discussion, with the same tests as in Theorem~\ref{thm:main} for $r\downarrow0$, so the bound is tight.
\end{proof}

\begin{remark}
The strong-converse argument applies to every message of the constant-composition subcode extracted in the proof of Theorem~\ref{thm:converse}: all its codewords have a common type $P_n\to P$, and the maximal sensing criterion supplies the same constant $\delta$ for every message (for a codeword $x^n(m)$, $\alpha_n$ and $\beta_n$ are the errors $\eps_{0,n}(m)$ and $\eps_{1,n}(m)$ of \eqref{eq:eps0} and \eqref{eq:eps1}). Hence the bound is uniform over the messages of that subcode. Using Theorem~\ref{thm:fixed-composition-stein} in place of Lemma~\ref{lem:cc-hoeffding-converse} in the last step of that proof gives the converse for the Neyman--Pearson formulation of the model: there is a composition $P$ with $R\leq\chi(P;\cN,\rho)$ and $E_{\rm NP}\leq D_{01}(P)$. The global support condition \eqref{eq:global-support-stein} is needed for this statement with unrestricted vanishing-frequency letters; if all codewords are instead restricted to $\supp P$, the original support condition \eqref{eq:support} suffices.
\end{remark}


\section{Examples}\label{sec:examples}

Throughout this section the quantities $\mu_P(s)$ and $H_P(r)$ are those defined in \eqref{eq:mu} and \eqref{eq:hoe-function}, with logarithms to base $2$.
For commuting sensor states, write their common eigenbasis spectra as
$\lambda_{\theta,x,j}>0$. Then
\begin{align}
 \mu_P(s)&=\sum_xP(x)\log_2\sum_j
 \lambda_{0,x,j}^{s}\lambda_{1,x,j}^{1-s},\label{eq:commuting-mu}\\
 \mu'_P(s)&=\frac{1}{\ln2}\sum_xP(x)
 \frac{\sum_j\lambda_{0,x,j}^{s}\lambda_{1,x,j}^{1-s}
 \ln(\lambda_{0,x,j}/\lambda_{1,x,j})}
 {\sum_j\lambda_{0,x,j}^{s}\lambda_{1,x,j}^{1-s}}.
 \label{eq:commuting-mup}
\end{align}
Differentiating the objective gives
\begin{equation}
 \frac{d}{ds}\frac{-sr-\mu_P(s)}{1-s}
 =-\frac{r+\mu_P(s)+(1-s)\mu'_P(s)}{(1-s)^2}.
\end{equation}
Thus every interior optimizer $s_*(r)$ satisfies
\begin{equation}\label{eq:optimizer-equation}
r+\mu_P(s_*)+(1-s_*)\mu'_P(s_*)=0.
\end{equation}
For commuting pairs, with the tilted distribution $w_{x,j}(s)$ of \eqref{eq:tilted}, put $\ell_{x,j}=\ln(\lambda_{0,x,j}/\lambda_{1,x,j})$.
Direct differentiation gives the useful variance identity
\begin{equation}\label{eq:mu-second-variance}
 \mu_P''(s)=\frac1{\ln2}\sum_xP(x)
 \operatorname{Var}_{w_x(s)}(\ell_{x,j})\geq0.
\end{equation}
In particular, $\mu_P$ is strictly convex if at least one letter with
$P(x)>0$ has a nonconstant log-likelihood ratio across its common-basis
eigenvalues. 

\begin{proposition}[]
\label{prop:unique-optimizer}
Assume the sensor states commute, have strictly positive eigenvalues, and
satisfy the strict-convexity condition following
\eqref{eq:mu-second-variance}. Define
\begin{equation}
 D_{01}=\sum_xP(x)D(\sigma_{0,x}\Vert\sigma_{1,x}),\qquad
 D_{10}=\sum_xP(x)D(\sigma_{1,x}\Vert\sigma_{0,x}).
\end{equation}
For every $0<r<D_{10}$, the Hoeffding objective $s\mapsto(-sr-\mu_P(s))/(1-s)$ in
\eqref{eq:hoe-function}, which is built from $\mu_P(s)$ of \eqref{eq:mu}, has a unique maximizer
$s_*(r)\in(0,1)$, characterized by
\begin{equation}
 r+\mu_P(s_*)+(1-s_*)\mu'_P(s_*)=0.
\end{equation}
The optimal exponent is
\begin{equation}\label{eq:analytic-H}
 H_P(r)=\frac{-s_*(r)r-\mu_P(s_*(r))}{1-s_*(r)}.
\end{equation}
Moreover, $H_P(0)=D_{01}$ and $H_P(r)=0$ for $r\geq D_{10}$.
\end{proposition}
\begin{proof}
Set $G_r(s)=r+\mu_P(s)+(1-s)\mu'_P(s)$. Then
\begin{equation}
 G_r'(s)=(1-s)\mu_P''(s)>0,\quad 0<s<1.
\end{equation}
The endpoint identities $\mu_P(0)=\mu_P(1)=0$ and
$\mu'_P(0)=-D_{10}$ imply
$G_r(0)=r-D_{10}<0$ and $G_r(1^-)=r>0$. Thus $G_r$ has exactly one
zero in $(0,1)$. Since the derivative of the Hoeffding objective is
$-G_r(s)/(1-s)^2$, this zero is its unique maximizer. Taking the limit
$s\uparrow1$ gives $H_P(0)=D_{01}$. If $r\geq D_{10}$, then
$G_r(s)\geq0$ for all $s\in[0,1)$, so the objective is maximized at
$s=0$ and its value is zero.
\end{proof}

In general, $s_*(r)$ has no elementary closed form; its value is obtained from a
unique scalar root, for example by bisection. This is an exact implicit
analytical characterization, not a closed-form solution in elementary
functions.

For a fixed distribution $P$, the closed rate--sensing boundary is
\begin{equation}\label{eq:fixed-P-region}
\begin{aligned}
 \mathcal R(P)=&
 \{(R,0,E_1):0\leq R\leq\chi(P;\mathcal N,\rho),\ E_1\geq0\}\\
 &{}\cup
 \{(R,E_0,E_1):0\leq R\leq\chi(P;\mathcal N,\rho),\
 E_0>0,\ 0\leq E_1\leq H_P(E_0)\}.
 \end{aligned}
\end{equation}
The operational achievable region is the closure of the union of these
sets over input distributions $P$ (with strict $R<\chi(P;\mathcal N,\rho)$
in the interior). The vertical ray at $E_0=0$ is degenerate: the sensor may
always reject hypothesis $0$, giving zero type-I exponent and zero type-II
error. 


\subsection{Commuting qubit examples}\label{sec:commqubit}

In each of the five examples below, the sensor states have the form $\sigma_{\theta,x}=(1-q_\theta)\,\omega_x+q_\theta\,\one/d$, where $\omega_x=\Tr_B\Omega(\rho_x)$ is the sensor state before the hypothesis acts and $d=\dim\cH_{C'}$. Hence the two states commute for every letter $x$, and their eigenvalues are at least $q_\theta/d>0$. Moreover, since $q_0<q_1$, an eigenvalue of $\omega_x$ above $1/d$ is mapped to a larger value under hypothesis $0$ than under hypothesis $1$, whereas an eigenvalue below $1/d$ is mapped to a smaller one. A state that is not maximally mixed has eigenvalues of both kinds, so the log-likelihood ratio $\ln(\lambda_{0,x,j}/\lambda_{1,x,j})$ is not constant. Thus the hypotheses of Proposition \ref{prop:unique-optimizer} hold in all five examples. Consequently, for $0<E_0<D_{10}$ the boundary $E_1=H_P(E_0)$ is computed as follows: solve \eqref{eq:optimizer-equation} for the unique root $s_*(E_0)$, which exists and can be found by bisection because $G_r$ is strictly increasing and changes sign, and then evaluate \eqref{eq:analytic-H}. At the endpoints, $H_P(0)=D_{01}$ and $H_P(E_0)=0$ for $E_0\geq D_{10}$. This is the procedure behind the numerical results of Section \ref{sec:numeric}.

We take the binary input ensemble
\begin{equation}
 P(0)=P(1)=\frac12,\qquad
 \rho_0=|0\rangle\langle0|,\quad \rho_1=|1\rangle\langle1|,
\end{equation}
and use hypothesis-dependent depolarizing maps
\begin{equation}
 \Phi^\theta(X)=(1-q_\theta)X+
 q_\theta\frac{\Tr X}{d}\one_d,\qquad
 q_0=0.05,\quad q_1=0.30.
\end{equation}

\paragraph{1. Universal symmetric qubit cloning.}
For the symmetric $1\to2$ universal qubit cloner, each clone has
marginal $2\rho/3+\one/6$. The receiver Holevo information and the
sensor eigenvalues are
\begin{equation}
 \chi_{\rm cl}=1-h_2(1/6),\qquad
 a_\theta=\frac{5-2q_\theta}{6},\quad
 b_\theta=\frac{1+2q_\theta}{6}.
\end{equation}
Thus
\begin{equation}
 \mu_{\rm cl}(s)=\log_2(a_0^sa_1^{1-s}+b_0^sb_1^{1-s}).
\end{equation}

\paragraph{2. Amplitude-damping isometry.}
Let
\begin{equation}
 W_\gamma|0\rangle=|0\rangle_B|0\rangle_C,\quad
 W_\gamma|1\rangle=\sqrt{1-\gamma}|1\rangle_B|0\rangle_C+
 \sqrt{\gamma}|0\rangle_B|1\rangle_C,\quad \gamma=0.30.
\end{equation}
Then
\begin{equation}
 \chi_{\rm AD}=h_2((1-\gamma)/2)-\tfrac12h_2(\gamma).
\end{equation}
The sensor spectra for input letters $0,1$ are
\begin{equation}
 (a_{\theta,0},b_{\theta,0})=(1-q_\theta/2,q_\theta/2),
\end{equation}
\begin{equation}
 (a_{\theta,1},b_{\theta,1})=
 ((1-q_\theta)(1-\gamma)+q_\theta/2,\
  (1-q_\theta)\gamma+q_\theta/2),
\end{equation}
and
\begin{equation}
 \mu_{\rm AD}(s)=\frac12\sum_{x=0}^1
 \log_2(a_{0,x}^sa_{1,x}^{1-s}+b_{0,x}^sb_{1,x}^{1-s}).
\end{equation}

\paragraph{3. Dephasing isometry.}
For
\begin{equation}
 W_p|\psi\rangle=\sqrt{1-p}|\psi\rangle_B|0\rangle_C+
 \sqrt p\,Z|\psi\rangle_B|1\rangle_C,\qquad p=0.20,
\end{equation}
the computational-basis ensemble has $\chi_{\rm deph}=1$. The sensor
states before depolarization are pure, and their spectra after the local
depolarizing maps are $(1-q_\theta/2,q_\theta/2)$. Hence
\begin{equation}
 \mu_{\rm deph}(s)=
 \log_2(a_0^sa_1^{1-s}+b_0^sb_1^{1-s}),
 \quad a_\theta=1-q_\theta/2,\ b_\theta=q_\theta/2.
\end{equation}
For this particular input ensemble the sensing curve is independent of $p$.

\paragraph{4. Measurement instrument.}
Consider the CPTP instrument
\begin{equation}
 \Omega_{\rm meas}(\rho)=\sum_{j=0}^1K_j\rho K_j^\dagger
 =\sum_{j=0}^1\langle j|\rho|j\rangle\,
 |j\rangle\langle j|_B\otimes|j\rangle\langle j|_C,
 \qquad K_j=|j\rangle_B|j\rangle_C\langle j|_A.
\end{equation}
The receiver obtains a perfectly distinguishable classical symbol, so
$\chi_{\rm meas}=1$. The sensor spectra and $\mu_{\rm meas}(s)$ coincide
with those of Example 3. The interaction is a measurement instrument,
not a coherent isometric splitting.

\paragraph{5. Erasure-type joint isometry.}
For qutrit outputs $B,C$, let
\begin{equation}
 W_\epsilon|j\rangle=\sqrt{1-\epsilon}|j\rangle_B|e\rangle_C+
 \sqrt{\epsilon}|e\rangle_B|j\rangle_C,\quad j=0,1,\quad
 \epsilon=0.20.
\end{equation}
The receiver Holevo information is $\chi_{\rm era}=1-\epsilon=0.8$.
The sensor state before depolarization is
$(1-\epsilon)|e\rangle\langle e|+\epsilon|j\rangle\langle j|$.
Its eigenvalues after depolarization are
\begin{equation}
 a_\theta=(1-q_\theta)(1-\epsilon)+q_\theta/3,\quad
 b_\theta=(1-q_\theta)\epsilon+q_\theta/3,\quad
 c_\theta=q_\theta/3,
\end{equation}
so
\begin{equation}
 \mu_{\rm era}(s)=
 \log_2(a_0^sa_1^{1-s}+b_0^sb_1^{1-s}+c_0^sc_1^{1-s}).
\end{equation}

\paragraph{Explicit scalar equations for the examples.} For direct evaluation, define $Z_k(s)$ by the following expressions:
\begin{align}
 Z_{\rm cl}(s)&=a_0^sa_1^{1-s}+b_0^sb_1^{1-s},\\
 Z_{{\rm AD},x}(s)&=a_{0,x}^sa_{1,x}^{1-s}+b_{0,x}^sb_{1,x}^{1-s},\\
 Z_{\rm deph}(s)=Z_{\rm meas}(s)
 &=a_0^sa_1^{1-s}+b_0^sb_1^{1-s},\\
 Z_{\rm era}(s)&=a_0^sa_1^{1-s}+b_0^sb_1^{1-s}+c_0^sc_1^{1-s}.
\end{align}
Here the eigenvalues are those specified in the five examples above. The
corresponding log-overlap functions are
\begin{equation}
\begin{aligned}
 \mu_{\rm cl}(s)&=\log_2 Z_{\rm cl}(s),\qquad
 \mu_{\rm AD}(s)=\frac12\sum_{x=0}^1\log_2 Z_{{\rm AD},x}(s),\\
 \mu_{\rm deph}(s)&=\mu_{\rm meas}(s)=\log_2 Z_{\rm deph}(s),\qquad
 \mu_{\rm era}(s)=\log_2 Z_{\rm era}(s).
\end{aligned}
\end{equation}
Thus each model's optimizer is obtained by substituting its displayed
$\mu_k$ into the single equation
\begin{equation}\label{eq:five-scalar-root}
r+\mu_k(s)+(1-s)\mu'_k(s)=0,\quad 0<s<1.
\end{equation}
For amplitude damping, in particular,
\begin{equation}
 r+\frac12\sum_{x=0}^1\left[
 \log_2 Z_{{\rm AD},x}(s)+
 \frac{1-s}{\ln2}\frac{Z'_{{\rm AD},x}(s)}{Z_{{\rm AD},x}(s)}
 \right]=0.
\end{equation}
For the other four models, the same explicit equation is
\begin{equation}
 r+\log_2 Z_k(s)+
 \frac{1-s}{\ln2}\frac{Z'_k(s)}{Z_k(s)}=0.
\end{equation}
The maximum type-II exponent is then given by
\eqref{eq:analytic-H}. The dephasing and measurement examples have the
same $Z_k$, and hence the same optimizer and sensing boundary.


\subsection{A noncommuting qubit example}
\label{subsec:noncommuting-example}
Consider the copying isometry
\begin{equation}
W|0\rangle_A=|0\rangle_B|0\rangle_C,\qquad
W|1\rangle_A=|1\rangle_B|1\rangle_C.
\end{equation}
The receiver channel completely dephases in the computational basis, so
for the equiprobable ensemble $P(0)=P(1)=1/2$,
$\rho_x=|x\rangle\langle x|$, its Holevo information is
$\chi=1$ bit. On the sensor take
\begin{equation}
\Phi^0=\mathcal D_q,\qquad
\Phi^1=\mathcal U_H\circ\mathcal D_q,\qquad q=0.2,
\end{equation}
where $\mathcal D_q(X)=(1-q)X+q\Tr(X)I/2$ and
$\mathcal U_H$ is the Hadamard unitary. The sensor states are
\begin{equation}
\begin{aligned}
\sigma_{0,0}&=\tfrac12(I+rZ),&
\sigma_{1,0}&=\tfrac12(I+rX),\\
\sigma_{0,1}&=\tfrac12(I-rZ),&
\sigma_{1,1}&=\tfrac12(I-rX),
\end{aligned}
\qquad r=1-q=0.8.
\end{equation}
For each input letter,
\begin{equation}
[\sigma_{0,x},\sigma_{1,x}]
=\frac{i r^2}{2}Y\ne0,
\end{equation}
so the hypothesis states genuinely do not commute. Their common
spectrum is $\lambda_+=(1+r)/2=0.9$ and
$\lambda_-=(1-r)/2=0.1$. Direct evaluation gives
\begin{equation}
\label{eq:noncomm-mu}
Q(s):=\Tr[\sigma_{0,x}^{s}\sigma_{1,x}^{1-s}]
=\frac12(\lambda_+^s+\lambda_-^s)
(\lambda_+^{1-s}+\lambda_-^{1-s}),\qquad
\mu_P(s)=\log_2 Q(s),
\end{equation}
independently of $x$. Consequently
\begin{equation}
D_{01}=D_{10}
=\lambda_+\log_2\lambda_+
+\lambda_-\log_2\lambda_-
-\frac12\log_2(\lambda_+\lambda_-)
\simeq1.267970.
\end{equation}
Also $Q(1/2)=0.8$, and hence
$-\log_2 Q(1/2)=0.321928$ bits. To verify uniqueness of the optimizer,
put $A(s)=\lambda_+^s+\lambda_-^s$. Then
\begin{equation}
\mu_P(s)=\frac{\log A(s)+\log A(1-s)-\log 2}{\ln2},
\end{equation}
and direct differentiation yields
\begin{equation}
\mu_P''(s)=\frac{1}{\ln2}\left[
\operatorname{Var}_{w(s)}(\ln\lambda)
+\operatorname{Var}_{w(1-s)}(\ln\lambda)\right]>0,
\quad
w_j(t)=\frac{\lambda_j^t}{A(t)}.
\end{equation}
Here $w(t)=(w_+(t),w_-(t))$ is the probability vector on the two eigenvalues $\lambda_\pm$ with components $w_j(t)$ as above, and $\operatorname{Var}_{w(t)}(\ln\lambda)=\sum_jw_j(t)(\ln\lambda_j)^2-\bigl(\sum_jw_j(t)\ln\lambda_j\bigr)^2$.
The strict inequality follows from $\lambda_+\ne\lambda_-$.
Consequently, for $0<E_0<D_{10}$ there is a unique interior optimizer,
which is the unique root of
\eqref{eq:optimizer-equation}; the exponent is obtained by
\eqref{eq:analytic-H}.


\subsection{Numerical evaluation}\label{sec:numeric}

\begin{figure}[htbp]
\centering
\includegraphics[width=0.82\linewidth]{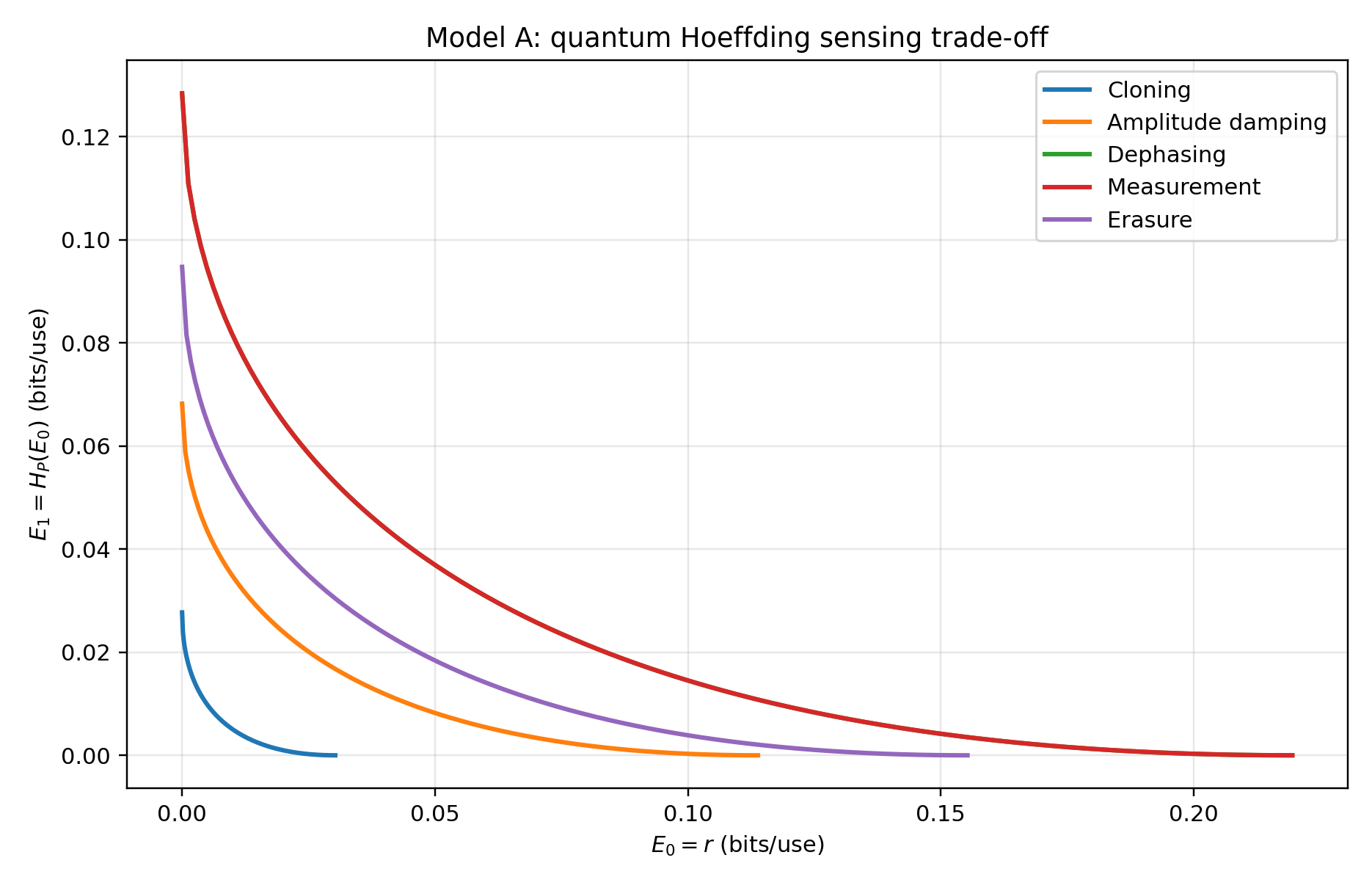}
\caption{The type-II exponent boundary $E_1=H_P(E_0)$ for the 
commuting qubit examples.}
\label{fig:tradeoff}
\end{figure}

\begin{figure}[htbp]
\centering
\includegraphics[width=0.82\linewidth]{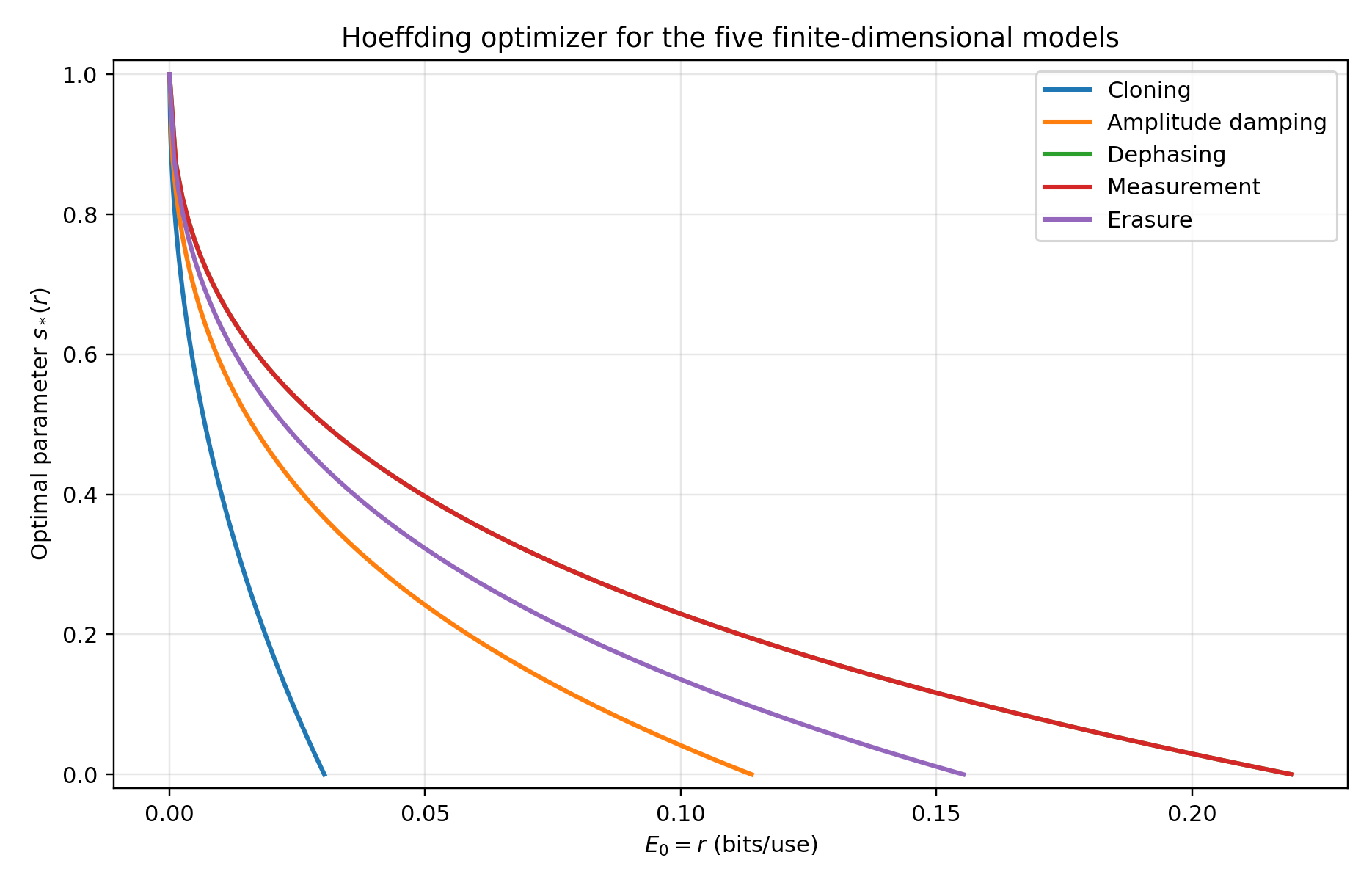}
\caption{The unique interior optimizer $s_*(E_0)$ for the commuting
qubit examples.}
\label{fig:optimizer}
\end{figure}

\begin{figure}[htbp]
\centering
\includegraphics[width=0.82\linewidth]{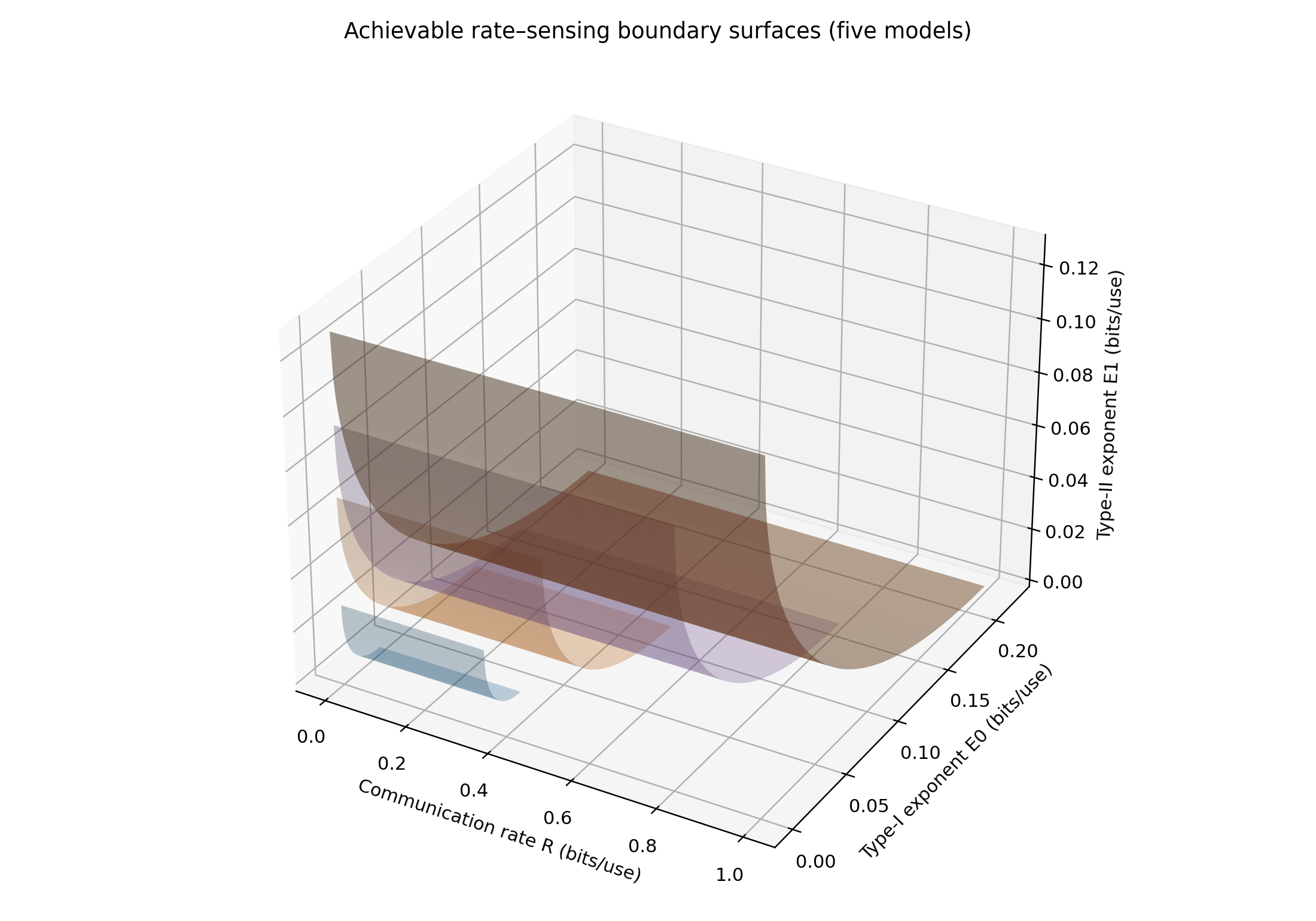}
\caption{Three-dimensional boundary surfaces
$E_1=H_P(E_0)$, $0\leq R\leq\chi$, for the commuting qubit examples.}
\label{fig:region3d}
\end{figure}

For the numerical illustration we use the parameter values above and solve
\eqref{eq:five-scalar-root} by bisection. The curves $E_1=H_P(E_0)$ and the optimizer $s_*(E_0)$ are
plotted in Figures~\ref{fig:tradeoff} and~\ref{fig:optimizer}; the
corresponding three-dimensional rate--exponent boundary surfaces are shown
in Figure~\ref{fig:region3d}.

\begin{figure}[htbp]
\centering
\includegraphics[width=0.9\linewidth]{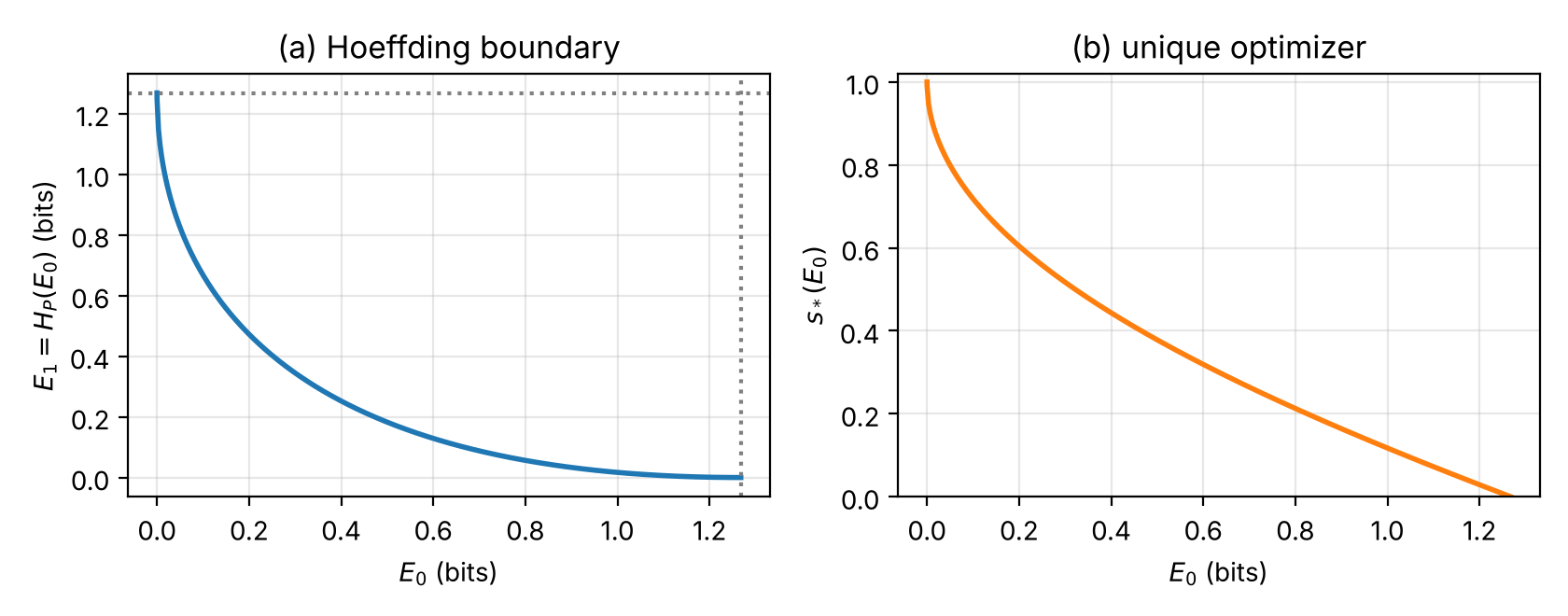}
\caption{Noncommuting qubit example of Section \ref{subsec:noncommuting-example} ($q=0.2$). (a) The type-II exponent boundary $E_1=H_P(E_0)$, which starts at $D_{01}=D_{10}\simeq1.268$ bits at $E_0=0$ and vanishes at $E_0=D_{10}$ (dotted lines). (b) The unique interior optimizer $s_*(E_0)$. The receiver Holevo information is $\chi=1$ bit for every point of the curve.}
\label{fig:noncomm}
\end{figure}

Figures~\ref{fig:tradeoff}--\ref{fig:region3d} show only the five commuting examples, which share one numerical procedure based on the eigenvalue formulas \eqref{eq:commuting-mu} and \eqref{eq:commuting-mup} and on the optimizer equation \eqref{eq:optimizer-equation}. The noncommuting qubit example of SubSection \ref{subsec:noncommuting-example} is treated separately, for two reasons. First, its receiver channel is a noiseless copy of the computational-basis input, so $\chi=1$ bit independently of $E_0$ and the rate axis of Figure \ref{fig:region3d} carries no information. Second, its sensing curve is governed by the closed-form overlap $Q(s)$ in \eqref{eq:noncomm-mu} rather than by eigenvalue sums. The computation is nevertheless the same: Proposition \ref{prop:unique-optimizer} is not needed, because the only properties used in its proof (strict convexity of $\mu_P$, $\mu_P(0)=\mu_P(1)=0$, and $\mu_P'(0)=-D_{10}$) were verified directly for this example. The root of \eqref{eq:optimizer-equation} is therefore again unique and is found by bisection, and $H_P$ follows from \eqref{eq:analytic-H}. The result is shown in Figure \ref{fig:noncomm}.

\begin{remark}[Interpretation of the numerical comparison]
The dephasing and measurement examples have identical sensing curves for
the selected computational-basis ensemble and depolarizing maps, although
their physical joint interactions are different. In the dephasing example,
the parameter $p$ does not affect the sensor spectrum for this ensemble.
The five commuting examples therefore illustrate both distinct receiver capacities
and the possibility of identical sensing performance arising from different
joint-channel realizations. The noncommuting qubit example in
Section~\ref{subsec:noncommuting-example} shows that the same general
finite-dimensional formula applies beyond the simultaneously diagonalizable
case.
\end{remark}


\section{Sensor without message knowledge}\label{sec:noknowledge}

In Sections \ref{sec:model}--\ref{sec:examples} the sensor knew the transmitted message $m$. We now remove this assumption. The codebook $\{x^n(m)\}_{m}$ is still public, so the transmitter, the receiver and the sensor all know it, but the message is uniformly distributed on $\{1,\ldots,M_n\}$ and only the transmitter knows its value. All other ingredients of Section \ref{sec:model} (finite alphabet, product encoding, joint channel, average decoding error) are unchanged, and the support condition \eqref{eq:support} is kept.


\subsection{Model and comparison with message knowledge}

Since the sensor cannot condition on $m$, it applies one test $0\leq T_n\leq\one$ on $C'^n$ for all messages. What it effectively observes is the mixture
\begin{equation}\label{eq:mixture}
 \varsigma_{\theta,n}:=\frac1{M_n}\sum_{m=1}^{M_n}\sigma_{\theta,x^n(m)},\qquad\theta\in\{0,1\}.
\end{equation}
The message-averaged sensing errors are
\begin{equation}\label{eq:nk-avg-errors}
 \bar\eps_{0,n}(T_n)=\Tr\bigl[(\one-T_n)\varsigma_{0,n}\bigr],\qquad
 \bar\eps_{1,n}(T_n)=\Tr\bigl[T_n\varsigma_{1,n}\bigr].
\end{equation}
They are the averages over $m$ of the errors \eqref{eq:eps0}--\eqref{eq:eps1} with $T_m=T_n$ for all $m$. We also consider the worst-message errors $\eps^{\max}_{\theta,n}(T_n)=\max_m\eps_{\theta,n}(m)\big|_{T_m=T_n}$. A triple $(R,E_0,E_1)$ is \emph{achievable without message knowledge} if there are codes with $\liminf_n n^{-1}\log M_n\geq R$ and $P^{\rm av}_{e,n}\to0$, and single tests $T_n$ whose errors have exponents at least $E_0$ and $E_1$ in the sense of Section \ref{sec:model}. The closures of the achievable triples under the averaged and the maximal criterion are denoted by $\cR^{\rm NK}_{\rm avg}$ and $\cR^{\rm NK}_{\rm max}$. The region with message knowledge, defined in Section \ref{sec:model}, is $\cR_{\rm A}$.

\begin{proposition}[Comparison with message knowledge]\label{prop:nk-comparison}
\begin{enumerate}[label=(\roman*),nosep]
\item $\cR^{\rm NK}_{\rm max}=\cR^{\rm NK}_{\rm avg}=:\cR^{\rm NK}$.
\item $\cR^{\rm NK}\subseteq\cR_{\rm A}$. In particular, every $(R,E_0,E_1)\in\cR^{\rm NK}$ with $E_0>0$ satisfies $R\leq\chi(P;\cN,\rho)$ and $E_1\leq\lim_{r\uparrow E_0}H_P(r)$ for some distribution $P$ on $\cX$, by Theorem \ref{thm:converse}.
\item The slice $R=0$ is the same with and without message knowledge: $\cR^{\rm NK}$ contains every point $(0,E_0,E_1)$ with $E_0\leq r$, $E_1\leq H_P(r)$.
\end{enumerate}
\end{proposition}

\begin{proof}
(i) Trivially $\eps^{\max}\geq\bar\eps$, so $\cR^{\rm NK}_{\rm max}\subseteq\cR^{\rm NK}_{\rm avg}$. Conversely, take codes and tests achieving $(R,E_0,E_1)$ in the averaged sense and put $a_\theta:=\bar\eps_{\theta,n}(T_n)$. By Markov's inequality, fewer than $M_n/4$ messages have $\eps_{0,n}(m)>4a_0$, and fewer than $M_n/4$ have $\eps_{1,n}(m)>4a_1$. The set $G_n$ of the remaining messages has at least $M_n/2$ elements. Keep only the messages in $G_n$, keep the test $T_n$ unchanged, and add $\sum_{m\notin G_n}\Lambda_m$ to one decoding operator $\Lambda_{m_0}$, $m_0\in G_n$, so that the decoder remains a POVM. The decoding error of every retained message does not increase, so the average decoding error over $G_n$ is at most $2P^{\rm av}_{e,n}\to0$. The rate decreases by at most one bit in total, and $\eps^{\max}_{\theta,n}\leq4a_\theta$, which does not change the exponents.

(ii) A code with a single test $T_n$ for all messages is a code with message-dependent tests $T_m:=T_n$, and the maximal criterion is the one of Section \ref{sec:model}. Hence $\cR^{\rm NK}_{\rm max}\subseteq\cR_{\rm A}$, and the stated bounds follow from Theorem \ref{thm:converse}.

(iii) Take $M_n=1$ and a single sequence $x^n$ of type $P_n\to P$. A single message makes the test automatically message-independent, and Lemma \ref{lem:fixed-type} together with $H_{P_n}(r)\to H_P(r)$ (proof of Theorem \ref{thm:main}) gives the claim.
\end{proof}

The unknown message acts on the sensor as a nuisance parameter with $2^{nR}$ values. Part (ii) says that not knowing it cannot help; the example of Section~\ref{subsec:nk-example} shows that it does hurt, and that the rate $R$ itself enters the type-II exponent.


\subsection{Achievability from the average sensor states}

For a distribution $P$ on $\cX$ put $\rho_P:=\sum_xP(x)\rho_x$. By linearity of $\cS^\theta$,
\begin{equation}
 \bar\sigma_{\theta,P}:=\sum_xP(x)\sigma_{\theta,x}=\cS^\theta(\rho_P),
\end{equation}
which is the sensor output for the average input state. Define
\begin{equation}\label{eq:mubar}
 \bar\mu_P(s):=\log\Tr\bigl[\bar\sigma_{0,P}^{\,s}\,\bar\sigma_{1,P}^{\,1-s}\bigr],\qquad
 \bar H_P(r):=\sup_{0\leq s<1}\frac{-sr-\bar\mu_P(s)}{1-s}.
\end{equation}
Thus $\bar H_P$ is the Hoeffding function \eqref{eq:hoe-function} of the single pair $\bar\sigma_{0,P},\bar\sigma_{1,P}$.

\begin{theorem}[Achievability without message knowledge]\label{thm:nk-avg}
Let $P$ be a distribution on $\cX$, $0\leq R<\chi(P;\cN,\rho)$ and $r\geq0$. Then $(R,E_0,E_1)\in\cR^{\rm NK}$ for all $0\leq E_0\leq r$ and $0\leq E_1\leq\bar H_P(r)$.
\end{theorem}

\begin{proof}
Fix $s\in[0,1)$ and $t\in\mathbb R$. Let $T_n$ be the projector onto the positive part of $\bar\sigma_{0,P}^{\otimes n}-2^{nt}\bar\sigma_{1,P}^{\otimes n}$. The argument in the proof of Lemma \ref{lem:fixed-type} uses only that the overlap factorizes over tensor factors. It gives
\begin{equation}
 \Tr\bigl[(\one-T_n)\bar\sigma_{0,P}^{\otimes n}\bigr]\leq2^{n[(1-s)t+\bar\mu_P(s)]},\qquad
 \Tr\bigl[T_n\bar\sigma_{1,P}^{\otimes n}\bigr]\leq2^{n[-st+\bar\mu_P(s)]}.
\end{equation}
With $t=-(r+\bar\mu_P(s))/(1-s)$ the first bound equals $2^{-nr}$ and the second equals $2^{-n\bar g_P(s)}$, where $\bar g_P(s):=(-sr-\bar\mu_P(s))/(1-s)$.

Now draw $X^n(1),\ldots,X^n(M_n)$ independently from $P^n$, with $M_n=\lceil2^{nR}\rceil$. By linearity,
\begin{equation}
 \mathbb E\,\varsigma_{\theta,n}=\mathbb E\,\sigma_{\theta,X^n(1)}=\bar\sigma_{\theta,P}^{\otimes n},
\end{equation}
so the expected message-averaged errors of the fixed test $T_n$ are exactly the two quantities bounded above. By the HSW theorem \cite{Holevo,Schumacher,Winter} (with the pretty-good or Hayashi--Nagaoka decoder built from the codebook), the expected average decoding error $\bar e_n$ tends to zero because $R<\chi(P;\cN,\rho)$. By Markov's inequality each of the three events ``decoding error $\leq4\bar e_n$'', ``$\bar\eps_{0,n}(T_n)\leq4\,\mathbb E\bar\eps_{0,n}(T_n)$'', ``$\bar\eps_{1,n}(T_n)\leq4\,\mathbb E\bar\eps_{1,n}(T_n)$'' fails with probability less than $1/4$, so some codebook satisfies all three. For this codebook the exponents are at least $r$ and $\bar g_P(s)$, and the rate is at least $R$. Choose $s$ with $\bar g_P(s)\geq\bar H_P(r)-\delta$, let $\delta\downarrow0$, and pass to the closure. Finally, the maximal-error version follows from Proposition \ref{prop:nk-comparison}(i).
\end{proof}

\begin{remark}
The test in the proof depends on the code only through the average input state $\rho_P$, and the exponent $\bar H_P$ depends on the ensemble $\{P(x),\rho_x\}$ only through $\rho_P$. Theorem \ref{thm:nk-avg} is a fully quantum statement: no commutativity assumption is needed on either the sensor or the receiver side.
\end{remark}

\begin{proposition}[Ordering]\label{prop:nk-jensen}
For every $P$ and $0\leq s<1$, $\mu_P(s)\leq\bar\mu_P(s)$. Hence $\bar H_P(r)\leq H_P(r)$ for every $r\geq0$, consistently with Proposition \ref{prop:nk-comparison}(ii). Equality holds if the sensor states $\sigma_{\theta,x}$ do not depend on $x\in\supp P$.
\end{proposition}

\begin{proof}
The map $(A,B)\mapsto\Tr A^{s}B^{1-s}$ is jointly concave on pairs of positive operators for $0\leq s\leq1$ (Lieb \cite{Lieb}). Hence $\sum_xP(x)\Tr[\sigma_{0,x}^s\sigma_{1,x}^{1-s}]\leq\Tr[\bar\sigma_{0,P}^s\bar\sigma_{1,P}^{1-s}]$. By Jensen's inequality for the logarithm, $\mu_P(s)=\sum_xP(x)\log\Tr[\sigma_{0,x}^s\sigma_{1,x}^{1-s}]$ is at most the logarithm of the left-hand side. Therefore $\mu_P\leq\bar\mu_P$, which gives $\bar g_P\leq g_P$ pointwise and so $\bar H_P\leq H_P$. If $\sigma_{\theta,x}$ is independent of $x$, both sides coincide.
\end{proof}


\subsection{A sharper bound for commuting sensor outputs}

Theorem \ref{thm:nk-avg} treats the $2^{nR}$ wrong messages as if the sensor were facing an i.i.d.\ average input. In the example of Section \ref{subsec:nk-example} this is far from optimal, and the optimal sensor exploits the structure of the specific codebook. We capture this when all sensor states commute.

\begin{assumption}\label{ass:commuting-sensor}
The sensor states $\sigma_{\theta,x}$, $\theta\in\{0,1\}$, $x\in\cX$, commute pairwise (equivalently, they are diagonal in a common basis of $\cH_{C'}$).
\end{assumption}

For $x,x'\in\cX$ put $q_s(x,x'):=\Tr[\sigma_{0,x}^{\,s}\sigma_{1,x'}^{\,1-s}]$ for $0<s<1$ and $q_0(x,x'):=\Tr[\Pi_{0,x}\,\sigma_{1,x'}]$, where $\Pi_{0,x}$ denotes the projector onto the support of $\sigma_{0,x}$ (so that $q_s$ is continuous at $s=0$). Then $\mu_P(s)=\sum_xP(x)\log q_s(x,x)$ as in \eqref{eq:mu}, and we define the \emph{cross-overlap}
\begin{equation}\label{eq:nu}
 \nu_P(s):=\log\sum_{x,x'\in\cX}P(x)P(x')\,q_s(x,x'),
\end{equation}
which compares the state of $\theta=0$ under one letter with the state of $\theta=1$ under an independent letter. For a code rate $R$ let
\begin{equation}\label{eq:mR}
 m_{P,R}(s):=\max\bigl\{\mu_P(s),\ R+\nu_P(s)\bigr\},\qquad
 H^{\rm NK}_{P,R}(r):=\sup_{0\leq s<1}\frac{-sr-m_{P,R}(s)}{1-s}.
\end{equation}

\begin{theorem}[Achievability for commuting sensor outputs]\label{thm:nk-commuting}
Under Assumption \ref{ass:commuting-sensor}, let $P$ be a distribution on $\cX$, $0\leq R<\chi(P;\cN,\rho)$ and $r\geq0$. Then $(R,E_0,E_1)\in\cR^{\rm NK}$ for all $0\leq E_0\leq r$ and $0\leq E_1\leq H^{\rm NK}_{P,R}(r)$. The receiver outputs need not commute.
\end{theorem}

\begin{proof}
Fix $s\in[0,1)$ and write $\mu=\mu_P(s)$, $\nu=\nu_P(s)$. For $x^n,x'^n\in\cX^n$ the overlap factorizes,
\begin{equation}
 \Tr\bigl[\sigma_{0,x^n}^{\,s}\sigma_{1,x'^n}^{\,1-s}\bigr]=\prod_{i=1}^nq_s(x_i,x'_i)=:q(x^n,x'^n).
\end{equation}
\emph{Random code.} Draw $M=\lceil2^{nR}\rceil$ codewords independently from $P^n$. By independence, $\mathbb E\,\frac1M\sum_{m\neq m'}q(X^n(m),X^n(m'))=(M-1)\bigl(\sum_{x,x'}P(x)P(x')q_s(x,x')\bigr)^n\leq M2^{n\nu}$. Let $F$ be the fraction of codewords whose type differs from $P$ by more than $n^{-1/3}$ in total variation (a codeword drawn from $P^n$ never uses letters outside $\supp P$); $\mathbb E F=:f_n\to0$ by Hoeffding's inequality \cite{HoeffdingIneq}. Let $\bar e_n\to0$ be the expected average decoding error of the HSW code \cite{Holevo,Schumacher,Winter}. By Markov's inequality there is a codebook $\cC$ for which simultaneously the decoding error is at most $4\bar e_n$, $F\leq4f_n$, and $S:=\frac1M\sum_{m\neq m'}q(x^n(m),x^n(m'))\leq4M2^{n\nu}$.

\emph{Expurgation.} Let $\cC'\subseteq\cC$ be the set of codewords with type within $n^{-1/3}$ of $P$, and $M'=|\cC'|\geq M/2$ for large $n$. As in the proof of Proposition \ref{prop:nk-comparison}(i), the restricted code has average decoding error at most $2\cdot4\bar e_n\to0$ and rate at least $R-o(1)$. Let $\varsigma'_\theta$ be the mixture \eqref{eq:mixture} over $\cC'$.

\emph{Overlap bound.} By Assumption \ref{ass:commuting-sensor} the states $\varsigma'_0,\varsigma'_1$ are diagonal in a common product basis, with entries $\varsigma'_\theta(y)=\frac1{M'}\sum_{m\in\cC'}\sigma_{\theta,x^n(m)}(y)$. For nonnegative numbers and $0\leq s\leq1$ one has $(\sum_ma_m)^s\leq\sum_ma_m^s$ and $(\sum_mb_m)^{1-s}\leq\sum_mb_m^{1-s}$. Therefore
\begin{align}
 \Tr\bigl[(\varsigma'_0)^s(\varsigma'_1)^{1-s}\bigr]&\leq\frac1{M'}\sum_{m,m'\in\cC'}q\bigl(x^n(m),x^n(m')\bigr)\\
&=\underbrace{\frac1{M'}\sum_{m\in\cC'}q\bigl(x^n(m),x^n(m)\bigr)}_{\text{same message}}+\underbrace{\frac1{M'}\sum_{\substack{m,m'\in\cC'\\m\neq m'}}q\bigl(x^n(m),x^n(m')\bigr)}_{\text{different messages}}.
\end{align}
A codeword of type $P_n$ has 
\begin{equation}
q(x^n,x^n)=2^{n\mu_{P_n}(s)}, \quad \text{and} \quad |\mu_{P_n}(s)-\mu_P(s)|\leq\|P_n-P\|_1\max_{x\in\supp P}|\log q_s(x,x)|,
\end{equation}
which is finite by \eqref{eq:support}. So the first term is at most $2^{n(\mu+\eta_n)}$ with $\eta_n\to0$. The second term is at most $\frac M{M'}S\leq8M2^{n\nu}\leq16\cdot2^{n(R+\nu)}$. Hence
\begin{equation}
 \Tr\bigl[(\varsigma'_0)^s(\varsigma'_1)^{1-s}\bigr]\leq2^{n(m+\eta_n)+5},\qquad m:=m_{P,R}(s).
\end{equation}

\emph{Test.} Let $T_n$ be the projector onto the positive part of $\varsigma_0'-2^{nt}\varsigma_1'$. The inequality used in Lemma \ref{lem:fixed-type} (Audenaert et al.\ \cite{ACMBV}) gives $\bar\eps_{0,n}\leq2^{nt(1-s)}\Tr[(\varsigma_0')^s(\varsigma_1')^{1-s}]$ and $\bar\eps_{1,n}\leq2^{-nts}\Tr[(\varsigma_0')^s(\varsigma_1')^{1-s}]$. With $t=-(r+m+\eta_n)/(1-s)$ the first error is at most $2^{-nr+5}$ and the second is at most $2^{-n(-sr-m)/(1-s)+o(n)}$. Optimizing over $s$ gives $H^{\rm NK}_{P,R}(r)$, and Proposition \ref{prop:nk-comparison}(i) turns the averaged criterion into the maximal one.
\end{proof}

\begin{remark}[Interpretation and comparison with Theorem \ref{thm:nk-avg}]
The term $\mu_P(s)$ is the overlap seen when the sensor faces the true message. The term $R+\nu_P(s)$ comes from the $2^{nR}$ other codewords: they contribute pairs (codeword under $\theta=0$, other codeword under $\theta=1$), and the number of such pairs costs the rate $R$ in the exponent. Under Assumption \ref{ass:commuting-sensor}, concavity of $t\mapsto t^s$ and $t\mapsto t^{1-s}$ gives $\nu_P(s)\leq\bar\mu_P(s)$, and $\mu_P(s)\leq\bar\mu_P(s)$ by Proposition \ref{prop:nk-jensen}. Hence $m_{P,R}(s)\leq\bar\mu_P(s)$, so Theorem \ref{thm:nk-commuting} is at least as good as Theorem \ref{thm:nk-avg} at every $s$ with $R+\nu_P(s)\leq\bar\mu_P(s)$. The two bounds are complementary, and $\cR^{\rm NK}$ contains the union of both regions. The cross term in \eqref{eq:mR} is an expected (annealed) quantity and is not claimed to be tight for small $R$; in particular the bound does not reduce to Proposition \ref{prop:nk-comparison}(iii) at $R=0$, where a single message has no cross term at all.
\end{remark}


\subsection{An exactly solvable example}\label{subsec:nk-example}

Let $\cX=\{0,1\}$, $\rho_x=|x\rangle\langle x|$, and let $\Omega$ be the classical copy of Section \ref{subsec:joint-channel}, so $\tau_x=|x\rangle\langle x|$ and $\chi(P)=h_2(P(1))$. The hypotheses are $\Phi^0=\id$ and $\Phi^1(X)=\Tr(X)\,\one/2$ (full depolarization). Then $\sigma_{0,x}=|x\rangle\langle x|$ and $\sigma_{1,x}=\one/2$ for both letters. These commute and satisfy \eqref{eq:support}. In words, under $\theta=0$ the sensor sees the codeword, and under $\theta=1$ it sees a uniformly random bit string.

\begin{proposition}[The example]\label{prop:nk-example}
\begin{enumerate}[label=(\alph*),nosep]
\item With message knowledge, for $E_0>0$
\begin{equation}
\cR_{\rm A}\cap\{E_0>0\}=\{(R,E_0,E_1):0\leq R\leq1,\ E_0 >0,\ 0\leq E_1\leq1\}.
\end{equation}
\item Without message knowledge, for $E_0>0$,
\begin{equation}
 \cR^{\rm NK}\cap\{E_0>0\}=\{(R,E_0,E_1):0\leq R\leq1,\ E_0>0,\ 0\leq E_1\leq1-R\}.
\end{equation}
\item Theorem \ref{thm:nk-commuting} reproduces the boundary $E_1=1-R$ exactly, whereas Theorem \ref{thm:nk-avg} with the uniform $P$ gives only $E_1=0$.
\end{enumerate}
\end{proposition}

\begin{proof}
(a) Here $\Tr[\sigma_{0,x}^s\sigma_{1,x}^{1-s}]=2^{-(1-s)}$ for both letters, so $\mu_P(s)=-(1-s)$ for every $P$ and $H_P(r)=\sup_s[-sr+(1-s)]/(1-s)=1-\inf_s\frac{sr}{1-s}=1$ for every $r\geq0$. Since $\chi(P)\leq1$ with equality at the uniform $P$, Theorems \ref{thm:main} and \ref{thm:converse} give the claim.

(b) \emph{Converse.} Let a code have $P^{\rm av}_{e,n}\to0$ and a test $T_n$ with $\bar\eps_{0,n}\to0$ (possible since $E_0>0$). The receiver channel is noiseless, so if $k$ messages share a codeword, their success probabilities add up to at most one. Hence at most a fraction $2P^{\rm av}_{e,n}$ of the messages share their codeword with another message, and at least $M_n(1-2P^{\rm av}_{e,n})$ messages have a unique codeword. Let $\mathcal D$ be the set of these codewords, and $\langle x|T_n|x\rangle=:t(x)\in[0,1]$. Since $\varsigma_{0,n}=\frac1{M_n}\sum_m|x^n(m)\rangle\langle x^n(m)|$ we get $1-\bar\eps_{0,n}\leq\frac1{M_n}\sum_mt(x^n(m))\leq\frac1{M_n}\sum_{x\in\mathcal D}t(x)+2P^{\rm av}_{e,n}$. So $\sum_{x\in\mathcal D}t(x)\geq M_n/2$ for large $n$, and
\begin{equation}
 \bar\eps_{1,n}=2^{-n}\Tr T_n\geq2^{-n}\sum_{x\in\mathcal D}t(x)\geq2^{-n}M_n/2,
\end{equation}
which gives $E_1\leq1-R$. \emph{Achievability.} For $R\leq1$ take $M_n=\lceil2^{nR}\rceil\leq2^n$ distinct strings. The receiver decodes without error. The sensor tests the projector onto the span of the codewords: $\bar\eps_{0,n}=0$ and $\bar\eps_{1,n}=M_n2^{-n}\approx2^{-n(1-R)}$. This test does not depend on $m$.

(c) Since $q_s(x,x')=2^{-(1-s)}$ for all $x,x'$, we have $\mu_P(s)=\nu_P(s)=-(1-s)$ and $m_{P,R}(s)=R-(1-s)$. Hence $H^{\rm NK}_{P,R}(r)=1-\inf_{0\leq s<1}\frac{sr+R}{1-s}=1-R$, the infimum being attained at $s=0$. For the uniform $P$, $\bar\sigma_{0,P}=\bar\sigma_{1,P}=\one/2$, so $\bar\mu_P\equiv0$ and $\bar H_P(r)=\sup_s\frac{-sr}{1-s}=0$.
\end{proof}

In this example the message-aware region allows $E_1=1$ at every rate, whereas without message knowledge the rate and the sensing exponent compete directly, $R+E_1\leq1$: the sensor can verify that the output is a codeword, but it cannot rule out the other $2^{nR}-1$ codewords that are equally consistent with the data under $\theta=0$.


\section{Conclusion and Outlook}\label{sec:conclusion}

We introduced a finite-dimensional quantum model of joint classical communication and channel discrimination in which the receiver and the sensor are two output systems of a single physical interaction $\Omega_{A\to BC}$. The unknown hypothesis acts on the sensor's system through an arbitrary local CPTP map and leaves the receiver marginal unchanged. Appendix \ref{app:estimation} shows that the same joint-channel model supports a second, different sensing task, the estimation of a continuous parameter, with the same decoupling structure at fixed composition. For the discrimination task, for a fixed finite signal alphabet, product-state encoding, average communication error and maximal sensing errors, we proved the following.
\begin{itemize}
\item Constant-composition HSW codes combined with sensor tests of quantum Hoeffding type give an achievable region (Theorem \ref{thm:main}), and a type-subcode reduction, the Holevo bound with Fano's inequality, and the quantum Hoeffding converse give a matching converse (Theorem \ref{thm:converse}). Thus the region is characterized as the closure of a union over compositions $P$ of sets with $R\leq\chi(P;\cN,\rho)$, $E_0\leq r$ and $E_1\leq H_P(r)$.
\item In the Neyman--Pearson regime, the pairs $R<\chi(P;\cN,\rho)$, $E_{\rm NP}<D_{01}(P)$ are achievable, and for fixed-composition products the sensor exponent cannot exceed $D_{01}(P)$ under the global support condition \eqref{eq:global-support-stein} (Theorem \ref{thm:fixed-composition-stein}).
\item The relevant noncommutative quantity is the Petz overlap $\Tr(\sigma_0^{s}\sigma_1^{1-s})$, with the exponent $s$ on the null-hypothesis state. For commuting sensor states it reduces exactly to the classical constant-composition Hoeffding formula.
\item The receiver's reliability is constrained by the Dalai--Winter sphere-packing bound for the same limiting composition that governs the sensing exponents (Proposition \ref{prop:dalai-winter-joint}), and reliability and sensing can be achieved simultaneously for arbitrary receiver output states (Theorem \ref{thm:simultaneous}), with a sharper exponent when they commute (Theorem \ref{thm:simultaneous-commuting}).
\item If the sensor does not know the message, the region is contained in the one with message knowledge, with the same $R=0$ slice (Proposition \ref{prop:nk-comparison}). It contains the region of Theorem \ref{thm:nk-avg}, built from the Petz overlap of the average sensor states, and, for commuting sensor outputs, the region of Theorem \ref{thm:nk-commuting}, in which the rate enters the type-II exponent. In an exactly solved example the containment is strict and the region is $R+E_1\leq1$ instead of $E_1\leq1$ (Proposition \ref{prop:nk-example}).
\item For a continuous parameter $\theta\in[0,1]$ the same model gives an exact rate--precision region in terms of the quantum Fisher information of the signal-state composition (Appendix \ref{app:estimation}, Theorem \ref{thm:est-aware}), with an inner bound when the sensor does not know the message.
\end{itemize}
We also gave five commuting examples and a genuinely noncommuting qubit example, with the optimizer and the Hoeffding boundary computed explicitly.

For a fixed composition, communication and sensing decouple: the rate depends on $P$ only through $\chi(P)$, and the sensing exponents only through $H_P$ (for estimation, the precision only through $\bar F_P$). The trade-off between the two tasks enters through the choice of the composition and of the signal ensemble, and through the fact that the channels seen by the receiver and by the sensor are marginals of one interaction.

The fixed-ensemble formulas suggest a natural optimization problem. For a prescribed positive type-I exponent $E_0$, define
\begin{equation}
\label{eq:sensing-constrained-capacity}
C_{\rm sens}(E_0,E_1):=
\sup_{\substack{\mathcal X\text{ finite},\,P,\,\{\rho_x\}:\\
H_P(E_0)\geq E_1}}
\chi(P;\mathcal N,\rho).
\end{equation}
The supremum is over finite signal ensembles on the input system and uses the sensor states induced by the same physical joint channel. Within the product-state, finite-alphabet model, every rate strictly below the supremum is achievable, by the optimal ensemble if the supremum is attained and by an approximating ensemble otherwise. Conversely, the fixed-ensemble converse implies that no admissible ensemble can support a larger communication rate while meeting the stated sensing constraint. Equation~\eqref{eq:sensing-constrained-capacity} is a variational characterization, not a claim that the optimization is convex or has a closed-form solution: both $\chi$ and $H_P$ depend on the ensemble, and the feasible set need not be convex under mixing of ensembles. The case $E_0=0$ is excluded because the degenerate always-reject test leaves the type-II exponent unconstrained.

For a sensor without message knowledge (Section \ref{sec:noknowledge}), define the counterpart $C^{\rm NK}_{\rm sens}(E_0,E_1):=\sup\{R:(R,E_0,E_1)\in\cR^{\rm NK}\}$ for $E_0>0$, for a fixed ensemble. Proposition \ref{prop:nk-comparison}(ii) gives $C^{\rm NK}_{\rm sens}\leq C_{\rm sens}$ for every fixed ensemble, where the right-hand side is the same quantity computed with message knowledge. For the ensemble of Proposition \ref{prop:nk-example} (Section \ref{subsec:nk-example}), $C_{\rm sens}=1$ for all $E_1\leq1$, whereas $C^{\rm NK}_{\rm sens}(E_0,E_1)=1-E_1$. Theorem \ref{thm:nk-avg} gives the lower bound $C^{\rm NK}_{\rm sens}(E_0,E_1)\geq\sup\{\chi(P;\cN,\rho):\bar H_P(E_0)\geq E_1\}$ in general. For the estimation task of Appendix \ref{app:estimation}, the analogous quantity $C_{\rm est}(v)=\sup\{\chi(P;\cN,\rho):\mathsf V_\pi(P)\leq v\}$ is, for a fixed ensemble, the value function of a convex program (Corollary \ref{cor:cest}), which is not known for the discrimination task.

Several natural extensions are left open.
\begin{itemize}
\item \emph{Entangled and non-product encodings.} The type-subcode reduction uses a fixed finite alphabet and product signal states and does not apply directly to arbitrary entangled encodings across channel uses.
\item \emph{Tightness of the receiver exponent in the simultaneous result.} For noncommuting $\tau_x$, Theorem \ref{thm:simultaneous} uses an i.i.d.-ensemble exponent $E_{\rm H}$, which is smaller than the constant-composition exponent available for commuting $\tau_x$. A constant-composition random-coding exponent for cq channels at prescribed $P$ (compare \cite{LiYang}) would close the gap to $E_{\rm sp}^{\rm cc}$ in Corollary \ref{cor:sandwich}.
\item \emph{Sensing in the strong-converse and Stein regimes.} The strong converse of Theorem \ref{thm:fixed-composition-stein} requires the global support condition \eqref{eq:global-support-stein} when codewords may contain letters of vanishing frequency. Whether it holds under the weaker condition \eqref{eq:support} alone, and an analogous strong converse for the sensor without message knowledge, are not addressed here.
\item \emph{Sensor without message knowledge: converse and noncommuting case.} Section \ref{sec:noknowledge} gives the outer bound $\cR^{\rm NK}\subseteq\cR_{\rm A}$, two achievability bounds and an exactly solved example, but no general converse that depends on the rate $R$. Two gaps remain: a converse matching Theorem \ref{thm:nk-commuting} (the example shows that the rate must enter), and an extension of the cross-term bound to noncommuting sensor outputs, for which the subadditivity step in its proof is not available.
\item \emph{Estimation.} Appendix \ref{app:estimation} treats one real parameter with a smooth prior of compact support. Open are a tight converse for the sensor without message knowledge, multiparameter estimation with incompatible generators, and rate--precision trade-offs for non-regular models.
\item \emph{Further structure of $C_{\rm sens}$.} Analytical properties of \eqref{eq:sensing-constrained-capacity}, and of its counterpart $C_{\rm sens}^{\rm NK}$ without message knowledge (Section \ref{sec:noknowledge}), remain to be studied. Concavity in suitable parameters is not to be expected in general: a classical example, which is also a special case of the quantum model and in which all sensor output states have full rank, indicates that the map $(E_0,E_1)\mapsto C_{\rm sens}(E_0,E_1)$ need not be jointly concave.
\end{itemize}


\appendix

\section{Continuous parameter estimation}\label{app:estimation}

In the main text the sensor discriminates two hypotheses. This appendix treats a different sensing task in the same model: the sensor channel depends on a continuous parameter $\theta\in[0,1]$, and the sensor must estimate it. The communication side is unchanged. The quantum Fisher information (QFI) of the sensor states takes the role that the Petz overlap plays for hypothesis testing, and the mean squared error (MSE) takes the role of the two error exponents.


\subsection{Model, regularity and figure of merit}

Let $\{\cS^\theta\}_{\theta\in[0,1]}$ be a family of sensor channels as in Section \ref{sec:model}, and $\sigma_{\theta,x}:=\cS^\theta(\rho_x)$. We assume the following regularity conditions for all $x\in\cX$.
\begin{enumerate}[label=(A\arabic*),nosep]
\item $\theta\mapsto\sigma_{\theta,x}$ is twice continuously differentiable in trace norm and has constant rank. The symmetric logarithmic derivative (SLD) $L_{\theta,x}$, defined by $\partial_\theta\sigma_{\theta,x}=\frac12(L_{\theta,x}\sigma_{\theta,x}+\sigma_{\theta,x}L_{\theta,x})$, then exists, and $F_Q(\sigma_{\theta,x}):=\Tr[\sigma_{\theta,x}L_{\theta,x}^2]$ is continuous in $\theta$.
\item The spectral projectors of $L_{\theta,x}$ are continuously differentiable in $\theta$ (for instance, the spectrum is nondegenerate with constant multiplicities).
\item The map $\theta\mapsto(\sigma_{\theta,x})_{x\in\cX}$ is injective on $[0,1]$.
\end{enumerate}
For a distribution $P$ on $\cX$ put
\begin{equation}\label{eq:Fbar}
 \bar F_P(\theta):=\sum_{x\in\cX}P(x)\,F_Q(\sigma_{\theta,x}).
\end{equation}
It is linear in $P$. Three standard facts are used: the QFI is additive on tensor products, $F_Q(\bigotimes_i\sigma_{\theta,x_i})=\sum_iF_Q(\sigma_{\theta,x_i})=n\bar F_{P_{x^n}}(\theta)$ \cite{Helstrom,Paris}; the classical Fisher information of any measurement is at most the QFI \cite{BraunsteinCaves}; and the QFI is monotone under CPTP maps in the parameter-dependent state \cite{Petz96}.

The prior is a density $\pi$ on $[0,1]$ with compact support $K=[a,b]\subset(0,1)$, which is continuous. For an estimator, that is, a POVM $\{\Lambda_k\}$ on $(C')^{\otimes n}$ with values $\hat\theta_k\in[0,1]$, the Bayesian risk on a state family $\{\varsigma_\theta\}$ is
\begin{equation}
 B(\hat\theta;\varsigma):=\int_0^1\pi(\theta)\sum_k(\hat\theta_k-\theta)^2\,\Tr[\Lambda_k\varsigma_\theta]\,d\theta .
\end{equation}
For $P$ with $\bar F_P>0$ on $K$ define
\begin{equation}\label{eq:Vpi}
 \mathsf V_\pi(P):=\int\frac{\pi(\theta)}{\bar F_P(\theta)}\,d\theta\in(0,\infty],
\end{equation}
with $\mathsf V_\pi(P)=\infty$ if $\bar F_P$ vanishes somewhere on $\supp\pi$ in such a way that the integral diverges. The map $P\mapsto\mathsf V_\pi(P)$ is convex, because $t\mapsto1/t$ is convex and $\bar F_P$ is linear in $P$.

\emph{With message knowledge}, an estimation code consists of the codewords, the decoder, and for each message $m$ an estimator $\hat\theta_m$ on $(C')^{\otimes n}$ for the product state $\sigma_{\theta,x^n(m)}=\bigotimes_i\sigma_{\theta,x_i(m)}$. The pair $(R,V)$ is \emph{achievable} if there are codes with $\liminf_nn^{-1}\log M_n\geq R$, $P^{\rm av}_{e,n}\to0$ and $\limsup_n\max_m\,n\,B(\hat\theta_m;\sigma_{\cdot,x^n(m)})\leq V$. Let $\cR^{\rm est}_{\rm A}(\pi)$ be the closure of the achievable pairs. \emph{Without message knowledge} the sensor uses one estimator $\hat\theta$ for all messages, and the risk is the message average $\frac1{M_n}\sum_mB(\hat\theta;\sigma_{\cdot,x^n(m)})=B(\hat\theta;\varsigma)$ with $\varsigma_\theta=\varsigma_{\theta,n}$ the mixture \eqref{eq:mixture}. The corresponding region is $\cR^{\rm est}_{\rm NK}(\pi)$.


\subsection{Estimation with message knowledge}

\begin{theorem}[Rate--precision region with message knowledge]\label{thm:est-aware}
Assume (A1)--(A3) and let $\pi$ be as above.
\begin{enumerate}[label=(\roman*),nosep]
\item \emph{(Converse.)} If $(R,V)\in\cR^{\rm est}_{\rm A}(\pi)$, then there is a distribution $P$ on $\cX$ with
\begin{equation}
 R\leq\chi(P;\cN,\rho),\qquad V\geq\mathsf V_\pi(P).
\end{equation}
This holds even if the maximal risk over messages is replaced by the average over messages.
\item \emph{(Achievability.)} Let $P$ satisfy $\bar F_P>0$ on $K$, and let $R<\chi(P;\cN,\rho)$ and $V>\mathsf V_\pi(P)$. Then $(R,V)\in\cR^{\rm est}_{\rm A}(\pi)$, with constant-composition codes.
\end{enumerate}
Consequently, $\cR^{\rm est}_{\rm A}(\pi)$ is the closure of $\bigcup_P\{(R,V):R\leq\chi(P;\cN,\rho),\ V\geq\mathsf V_\pi(P)\}$.
\end{theorem}

\begin{proof}[Proof of (i)]
\emph{Rate.} For a code with $P^{\rm av}_{e,n}\to0$, Fano's inequality and the Holevo bound give $R\leq\chi(\bar P_n;\cN,\rho)+o(1)$, where $\bar P_n:=\frac1{M_n}\sum_mP_{x^n(m)}$ is the composition averaged over the codebook (the Holevo information of the product-state ensemble is at most the sum of its single-letter Holevo informations, which is at most $n\chi(\bar P_n)$ by concavity of $\chi$ in $P$) \cite{Holevo}.

\emph{Risk of one message.} Fix a message $m$ with composition $P_m$ and its estimator $\hat\theta$. Fix $w>0$ small and put $\theta_j=a+jw/2$. Let $\lambda_j(\theta):=\frac2w\cos^2\!\bigl(\pi(\theta-\theta_j)/w\bigr)$ on $I_j:=[\theta_j-w/2,\theta_j+w/2]$, which is a smooth density vanishing at the endpoints, with Fisher information of the prior $J(\lambda_j)=4\pi^2/w^2$. Since $\sum_j\frac w2\lambda_j=1$ on $[a,b]$, we have $B\geq\sum_j\frac w2(\min_{I_j}\pi)\int\lambda_jr_m$, where $r_m(\theta)=\mathbb E_\theta(\hat\theta-\theta)^2$ and the sum is over windows covering $K$ inside $(0,1)$ (we take $w$ small enough). The van Trees inequality of Gill and Levit \cite{GillLevit}, applied to the classical model of measurement outcomes, gives $\int\lambda_jr_m\geq\bigl(\int\lambda_jF_{\rm cl}+J(\lambda_j)\bigr)^{-1}$, where $F_{\rm cl}\leq n\bar F_{P_m}$ is the classical Fisher information of the measurement. Hence
\begin{equation}\label{eq:vt-bound}
 n\,B(\hat\theta;\sigma_{\cdot,x^n(m)})\;\geq\;\Phi_{w,n}(P_m):=\sum_j\frac w2\,\frac{\min_{I_j}\pi}{\ell_j(P_m)+4\pi^2/(nw^2)},\qquad
 \ell_j(P):=\int\lambda_j\bar F_P.
\end{equation}
Each $\ell_j$ is linear in $P$, so each term of $\Phi_{w,n}$ is of the form $1/(\text{affine})$ and $\Phi_{w,n}$ is convex in $P$.

\emph{Average over messages.} By Jensen's inequality, $\max_m nB_m\geq\frac1{M_n}\sum_m nB_m\geq\Phi_{w,n}(\bar P_n)$. Along a subsequence $\bar P_n\to P$ (compactness of the simplex), $\ell_j(\bar P_n)\to\ell_j(P)$ and $R\leq\chi(P)$ in the limit, so for fixed $w$,
\begin{equation}
 \liminf_n\max_m nB_m\geq\sum_j\frac w2\frac{\min_{I_j}\pi}{\ell_j(P)}.
\end{equation}
As $w\downarrow0$, uniform continuity of $\pi$ and $\bar F_P$ on $K$ shows that the right-hand side converges to $\mathsf V_\pi(P)$ (also in the divergent case, by Fatou's lemma).
\end{proof}

For (ii) we need an estimator that attains the QFI uniformly over $K$. The two-step procedure of Gill and Massar \cite{GillMassar} does this for i.i.d.\ states. Here the data consist of a finite number of independent letter classes, and the argument carries over.

\begin{lemma}[Asymptotically efficient estimation at fixed composition]\label{lem:est-efficient}
Assume (A1)--(A3). Let $P$ be a distribution on $\cX$ with $\bar F_P>0$ on $K$, and $P_n\to P$ types. There are estimators $\hat\theta_n[x^n]$ for the product states $\bigotimes_i\sigma_{\theta,x_i}$, $x^n$ of type $P_n$, whose performance depends on $x^n$ only through its type, such that
\begin{equation}
 \sup_{\theta\in K}\Bigl|\,n\,\mathbb E_\theta(\hat\theta_n-\theta)^2-\frac1{\bar F_P(\theta)}\Bigr|\longrightarrow0 .
\end{equation}
\end{lemma}

\begin{proof}
\emph{Pilot stage.} Use $\lceil\sqrt n\rceil$ of the positions, spread proportionally over the letters in $\supp P$, and measure an informationally complete POVM on each. By Hoeffding's inequality the empirical state estimates $\sigma_{\theta,x}$ to within $n^{-1/4}$ with probability at least $1-e^{-c\sqrt n}$, uniformly in $\theta\in K$. By (A1), (A3), $\bar F_P>0$ and compactness, the inverse of the (injective, $C^1$) map $\theta\mapsto(\sigma_{\theta,x})_x$ is Lipschitz on $K$. This gives a pilot estimate $\tilde\theta$ with $|\tilde\theta-\theta|\leq Cn^{-1/4}$ with the same probability.

\emph{Main stage.} For each of the remaining positions with letter $x$, measure the spectral projectors of the SLD $L_{\tilde\theta,x}$. Conditionally on $\tilde\theta$, the outcomes are independent, with the letter-class $x$ outcomes i.i.d.\ with distribution $p_{\theta,x}(k\mid\tilde\theta)$. The classical Fisher information $F_{{\rm cl},x}(\theta;\tilde\theta)$ of this measurement at $\theta$ equals $F_Q(\sigma_{\theta,x})$ at $\tilde\theta=\theta$ and, by (A1) and (A2), is continuous in $(\theta,\tilde\theta)$. Hence $\sum_xnP_n(x)F_{{\rm cl},x}(\theta;\tilde\theta)=n\bar F_P(\theta)(1+o(1))$ uniformly on the event $|\tilde\theta-\theta|\leq Cn^{-1/4}$. The maximum likelihood estimator of this regular classical model is asymptotically efficient, uniformly over compact parameter sets \cite{IbragimovHasminskii}.

\emph{Risk.} Since $\hat\theta_n\in[0,1]$, the contribution of the pilot-failure event to $n\mathbb E_\theta(\hat\theta_n-\theta)^2$ is at most $ne^{-c\sqrt n}\to0$. The measurement at position $i$ depends only on the letter $x_i$ and on $\tilde\theta$, so the risk depends on $x^n$ only through its type.

\emph{Conclusion.} Fix $\eta>0$. The map $(\theta,\tilde\theta)\mapsto F_{{\rm cl},x}(\theta;\tilde\theta)$ is uniformly continuous on the compact set $K\times K$, and $P_n\to P$. Hence there is $n_0$ such that for $n\geq n_0$ and all $\theta\in K$, $|\tilde\theta-\theta|\leq Cn^{-1/4}$ implies $\bigl|\sum_xP_n(x)F_{{\rm cl},x}(\theta;\tilde\theta)-\bar F_P(\theta)\bigr|\leq\eta$. The main stage uses $n-\lceil\sqrt n\rceil$ positions, so conditionally on a successful pilot the Fisher information of the data is $n\,(1+o(1))\bigl(\bar F_P(\theta)\pm\eta\bigr)$, and by the uniform efficiency of the maximum likelihood estimator \cite{IbragimovHasminskii}, $n\,\mathbb E_\theta[(\hat\theta_n-\theta)^2\mid\text{success}]=(1+o(1))/(\bar F_P(\theta)\pm\eta)$ uniformly in $\theta\in K$. Since $\bar F_P$ is continuous and positive on $K$, it is bounded below there by a positive constant. Adding the pilot-failure contribution $o(1)$ from the previous step, and letting $\eta\downarrow0$, gives $\sup_{\theta\in K}\bigl|n\,\mathbb E_\theta(\hat\theta_n-\theta)^2-1/\bar F_P(\theta)\bigr|\to0$, which is the claim of the lemma.
\end{proof}

\begin{proof}[Proof of (ii)]
Let $\cC_n$ be the constant-composition codes of type $P_n\to P$ with rate at least $R$ and $P^{\rm av}_{e,n}\to0$, as in the proof of Theorem \ref{thm:main}. For each message apply the estimator of Lemma \ref{lem:est-efficient}. By the lemma the bound is uniform over all codewords of type $P_n$, and $\pi$ is supported on $K$, so $n\,B(\hat\theta_m;\sigma_{\cdot,x^n(m)})\to\mathsf V_\pi(P)$ uniformly in $m$. This gives $V>\mathsf V_\pi(P)$. The last statement follows from (i) and (ii).
\end{proof}

\begin{corollary}[Estimation-constrained capacity]\label{cor:cest}
For $v>0$ define $C_{\rm est}(v):=\sup\{R:(R,v)\in\cR^{\rm est}_{\rm A}(\pi)\}$. Then
\begin{equation}
 C_{\rm est}(v)=\sup\bigl\{\chi(P;\cN,\rho):\ \mathsf V_\pi(P)\leq v\bigr\},
\end{equation}
the supremum of a concave function over a convex set. In particular, $C_{\rm est}$ is nondecreasing and concave in $v$, and equals the capacity $\max_P\chi(P;\cN,\rho)$ once $v\geq\mathsf V_\pi(P^\star)$ for a capacity-achieving $P^\star$.
\end{corollary}

Concavity of $C_{\rm est}$ is the usual property of the value function of a convex program in the right-hand side of its constraint; it follows from the convexity of $P\mapsto\mathsf V_\pi(P)$ and the concavity of $\chi$.


\subsection{Sensor without message knowledge}

Let $\sigma_{\theta,P}:=\sum_xP(x)\sigma_{\theta,x}=\cS^\theta(\rho_P)$ be the average sensor state, as in Section \ref{sec:noknowledge}. The QFI of the average state is at most the average QFI,
\begin{equation}\label{eq:qfi-convex}
 F_Q(\sigma_{\theta,P})\leq\bar F_P(\theta).
\end{equation}
Indeed, $\sigma_{\theta,P}$ is the marginal of the classical--quantum state $\sum_xP(x)|x\rangle\langle x|\otimes\sigma_{\theta,x}$, whose QFI is $\sum_xP(x)F_Q(\sigma_{\theta,x})=\bar F_P(\theta)$ (a direct sum of families), and the QFI is monotone under the partial trace.

\begin{theorem}[Without message knowledge]\label{thm:est-NK}
Assume (A1)--(A3).
\begin{enumerate}[label=(\roman*),nosep]
\item $\cR^{\rm est}_{\rm NK}(\pi)\subseteq\cR^{\rm est}_{\rm A}(\pi)$.
\item Let $P$ be such that $\sigma_{\theta,P}$ satisfies (A1)--(A3) and $F_Q(\sigma_{\theta,P})>0$ on $K$. For $R<\chi(P;\cN,\rho)$ and
\begin{equation}
 V>\mathsf V^{\rm iid}_\pi(P):=\int\frac{\pi(\theta)}{F_Q(\sigma_{\theta,P})}\,d\theta,
\end{equation}
the pair $(R,V)$ lies in $\cR^{\rm est}_{\rm NK}(\pi)$. By \eqref{eq:qfi-convex}, $\mathsf V^{\rm iid}_\pi(P)\geq\mathsf V_\pi(P)$.
\end{enumerate}
\end{theorem}

\begin{proof}
(i) An estimator independent of $m$ is a particular message-dependent estimator, and the message-averaged risk is at most the maximal one. Part (i) of Theorem \ref{thm:est-aware} was proved for the averaged risk, so the converse applies.

(ii) Apply Lemma \ref{lem:est-efficient} to the single-letter family $\sigma_{\theta,P}$ (an alphabet with one letter). This gives a fixed estimator $\hat\theta_n$ on $(C')^{\otimes n}$ with $nB(\hat\theta_n;\sigma_{\cdot,P}^{\otimes n})\to\mathsf V^{\rm iid}_\pi(P)$. Draw $M_n=\lceil2^{nR}\rceil$ codewords i.i.d.\ from $P^n$. For a fixed estimator, $B(\hat\theta_n;\varsigma)$ is an affine function of the mixture $\varsigma_\theta$, and $\mathbb E\,\varsigma_{\theta,n}=\sigma_{\theta,P}^{\otimes n}$ (see the proof of Theorem \ref{thm:nk-avg}), so the expected risk of the random code equals $B_n:=B(\hat\theta_n;\sigma_{\cdot,P}^{\otimes n})$. By Lemma \ref{lem:hayashi-rc} the expected average decoding error is at most $2^{-n\kappa}$ for some $\kappa>0$ (since $R<\chi$). Put $\delta_n=1/\log n$ and $\kappa_n=2\log n$. By Markov's inequality, the risk exceeds $(1+\delta_n)B_n$ with probability at most $1/(1+\delta_n)=1-\delta_n/(1+\delta_n)$, and the decoding error exceeds $\kappa_n2^{-n\kappa}$ with probability at most $1/\kappa_n<\delta_n/(1+\delta_n)$ for $n\geq3$. Hence some codebook satisfies both, with decoding error tending to zero and $nB\leq(1+\delta_n)nB_n\to\mathsf V^{\rm iid}_\pi(P)$.
\end{proof}

The factor $1+\delta_n$ is the reason why the message-averaged criterion is used here: unlike for error exponents, a constant factor is not harmless for the MSE constant, so the Markov expurgation to a maximal criterion (Proposition \ref{prop:nk-comparison}(i)) would cost a factor and is not used. Theorem \ref{thm:est-NK} is an inner bound; we do not claim that it is tight.


\subsection{An example: phase estimation with a copied control bit}

Let $\cX=\{0,1\}$, $\rho_x=|x\rangle\langle x|$, and let $\Omega$ be the classical copy of Section \ref{subsec:joint-channel}, so that the receiver sees $x$ noiselessly and $\chi(P)=h_2(p)$ with $p:=P(0)$. The sensor channel is the measure-and-prepare map
\begin{equation}
 \cS^\theta(X)=\langle0|X|0\rangle\,|\psi_\theta\rangle\langle\psi_\theta|+\langle1|X|1\rangle\,|0\rangle\langle0|,\qquad
 |\psi_\theta\rangle=\tfrac1{\sqrt2}\bigl(|0\rangle+e^{i\varphi\theta}|1\rangle\bigr),
\end{equation}
with $0<\varphi<2\pi$. Letter $0$ writes the unknown phase on a qubit, letter $1$ is uninformative. Then (A1)--(A3) hold (pure states, nondegenerate SLD, injectivity because $\varphi<2\pi$), and $F_Q(\sigma_{\theta,0})=\varphi^2$, $F_Q(\sigma_{\theta,1})=0$. Hence $\bar F_P(\theta)=p\varphi^2$, independent of $\theta$, and $\mathsf V_\pi(P)=1/(p\varphi^2)$ for every $\pi$.

\emph{With message knowledge}, Theorem \ref{thm:est-aware} gives the region $R\leq h_2(p)$, $V\geq1/(p\varphi^2)$, and by Corollary \ref{cor:cest}
\begin{equation}
 C_{\rm est}(v)=\begin{cases}
 0 & \text{if } v<1/\varphi^2\ \text{(infeasible, taking } p=1),\\
 h_2\bigl(1/(v\varphi^2)\bigr)& \text{if } 1/\varphi^2\leq v<2/\varphi^2,\\
 1 & \text{if } v\geq2/\varphi^2.
 \end{cases}
\end{equation}
(For $v<1/\varphi^2$ no rate is achievable at this precision; we write $0$ for the empty set.) The full rate $R=1$ is possible exactly when the estimator may use $p=1/2$, at precision $v=2/\varphi^2$.

\emph{Without message knowledge}, the average sensor state is $\sigma_{\theta,P}=p|\psi_\theta\rangle\langle\psi_\theta|+(1-p)|0\rangle\langle0|$, with Bloch vector $r=(p\cos\varphi\theta,\,p\sin\varphi\theta,\,1-p)$. Since $|r|^2=p^2+(1-p)^2$ and $r\cdot\partial_\theta r=0$, the qubit formula $F_Q=|\partial_\theta r|^2+(r\cdot\partial_\theta r)^2/(1-|r|^2)$ gives
\begin{equation}
 F_Q(\sigma_{\theta,P})=p^2\varphi^2,\qquad\mathsf V^{\rm iid}_\pi(P)=\frac1{p^2\varphi^2}=\frac1p\,\mathsf V_\pi(P).
\end{equation}
Thus the inner bound of Theorem \ref{thm:est-NK} loses a factor $1/p$ in the variance. At the full rate ($p=1/2$) it gives $V>4/\varphi^2$, against $2/\varphi^2$ with message knowledge. The outer bound is the message-aware region. The gap between the two, which in the hypothesis-testing example of Section \ref{subsec:nk-example} was closed by a codebook-aware test, is not closed here.
\subsection*{Acknowledgments}
Parts of this manuscript were prepared with the assistance of Claude Code, developed by Anthropic. The tool was used to identify relevant literature, explore proof strategies, and improve the writing of selected sections, following the authors’ instructions. All content, claims, and conclusions have been carefully reviewed and verified by the authors to ensure accuracy and originality.


\end{document}